\documentclass[%
	reprint,
	amsmath,amssymb,
	aps,
	prb,
]{revtex4-2}

\usepackage{tikz}
\usepackage{pifont}
\usepackage{graphicx}
\usepackage{dcolumn}
\usepackage{bm}

\usepackage{multirow}
\usepackage{mathrsfs}
\usepackage{hyperref}
\hypersetup{
	colorlinks = true,
	urlcolor = blue,
	linkcolor = blue,
	citecolor = green,
	filecolor = magenta,
}

\usepackage{pict2e}
\makeatletter
\DeclareRobustCommand{\loplus}{\mathbin{\mathpalette\dog@lsemi{+}}}
\DeclareRobustCommand{\lotimes}{\mathbin{\mathpalette\dog@lsemi{\times}}}
\DeclareRobustCommand{\roplus}{\mathbin{\mathpalette\dog@rsemi{+}}}
\DeclareRobustCommand{\rotimes}{\mathbin{\mathpalette\dog@rsemi{\times}}}

\newcommand{\dog@rsemi}[2]{\dog@semi{#1}{#2}{-90,90}}
\newcommand{\dog@lsemi}[2]{\dog@semi{#1}{#2}{270,90}}
\newcommand{\dog@semi}[3]{%
  \begingroup
  \sbox\z@{$\m@th#1#2$}%
  \setlength{\unitlength}{\dimexpr\ht\z@+\dp\z@\relax}%
  \makebox[\wd\z@]{\raisebox{-\dp\z@}{%
    \begin{picture}(1,1)
    \linethickness{\variable@rule{#1}}
    \roundcap
    \put(0.5,0.5){\makebox(0,0){\raisebox{\dp\z@}{$\m@th#1#2$}}}
    \put(0.5,0.5){\arc[#3]{0.5}}
    \end{picture}%
  }}%
  \endgroup
}
\newcommand{\variable@rule}[1]{%
  \fontdimen8  
  \ifx#1\displaystyle\textfont3\else
    \ifx#1\textstyle\textfont3\else
      \ifx#1\scriptstyle\scriptfont3\else
        \scriptscriptfont3\relax
  \fi\fi\fi
}
\makeatother

\newcommand{\ud}{\mathrm{d}}
\newcommand{\pd}{\partial}
\newcommand{\lie}{\mathscr L}
\newcommand{\order}[1]{\mathcal O\left(#1\right)}
\newcommand{\scri}{\mathscr I^+}

\newcommand{\sD}{\mathscr{D}}
\newcommand{\sC}{\mathscr{C}}

\newcommand{\rsD}{\mathring{\mathscr{D}}}
\newcommand{\scR}{{\mathscr{R}}}
\newcommand{\tsD}{\tilde{\mathscr{D}}}
\newcommand{\tdu}{{\tilde{u}}}

\newcommand{\tmu}{{\tilde{\mu}}}
\newcommand{\tnu}{{\tilde{\nu}}}
\newcommand{\trho}{{\tilde{\rho}}}
\newcommand{\tsigma}{{\tilde{\sigma}}}

\newcommand{\mcB}{{\mathcal{S}}}
\newcommand{\mcC}{{\mathcal{C}}}

\newcommand{\mcM}{{\mathscr{M}}}
\newcommand{\mcG}{{\mathcal{G}}}
\newcommand{\mcT}{{\mathcal{T}}}
\newcommand{\mcW}{{\mathcal{W}}}

\newcommand{\cP}{{\mathscr{P}}}
\newcommand{\cQ}{{\mathscr{Q}}}
\newcommand{\cS}{{\mathscr{S}}}
\newcommand{\cK}{{\mathscr{K}}}
\newcommand{\cM}{{\mathscr{M}}}
\newcommand{\cC}{{C}}

\newcommand{\cJ}{{{N}}}

\newcommand{\jac}{\mathcal{J}}
\newcommand{\ijac}{\mathcal{L}}

\newcommand{\Gj}{{\text{Gj}}}

\begin{document}


\title{More on the vacuum transition and gravitational memory effects of the C-metric}

\author{Shaoqi Hou}
\email{hou.shaoqi@whu.edu.cn}
\affiliation{School of Physics, Wuhan University, Wuhan, Hubei 430072, China}

\date{\today}

\begin{abstract}
    The gravitational memory effect can be interpreted as the vacuum transition.
    In this work, we study these phenomena in the C-metric.
    To extract the asymptotic properties of the C-metric, we use the conformal completion formalism and modify it.
    The modification allows to define the gravitational vacuum in general terms, and enlarge the asymptotic symmetry group.
    After one computes the asymptotic shear tensor of the C-metric, and analyzes its initial and final forms, one unearths two types of the vacuum transition, namely, the supertranslation and superboost transitions.
    Thus, there are three types of the memory effect, the conventional displacement memory, the velocity kick memory and the new nonlinear displacement memory.
    The conventional displacement memory is due to the supertranslation transition, the velocity kick memory is related to the superboost transition, and the new nonlinear displacement memory occurs because of the coexistence of the both transitions.
    Very interestingly, although the superboost transition takes place, the 2-metric remains to be the round one in the whole process, which is beyond the usual expectation.
\end{abstract}

\maketitle


\section{Introduction}
\label{sec-int}

The gravitational memory effect  generally means the lasting change in the relative distance between test particles, situated far away from the center of gravity, due to the emission of the gravitational wave \cite{Zeldovich:1974gvh,Braginsky:1986ia,Christodoulou1991,Thorne:1992sdb}.
This change in the relative distance is actually proportional to the asymptotic shear tensor $c_{ab}$ of the gravitational field \cite{Christodoulou1991,Strominger:2014pwa,Flanagan:2015pxa}, which is the radius independent part of the extrinsic curvature of the null cone originated from the source of gravity \cite{Bondi:1962px,Sachs:1962wk,Barnich:2010eb,Freidel:2021fxf}.
Usually, $c_{ab}$ is independent of the retarded time $u$ both before ($u<u_i$) and after $(u>u_f)$ the emission of the gravitational wave, but $\Delta c_{ab}=c_{ab}(u>u_f)-c_{ab}(u<u_i)\ne0$.
This leads to the gravitational memory effect.

The state with the $u$-independent shear tensor is called non-radiative \cite{Flanagan:2015pxa}.
If one further requires $c_{ab}$ to be parity even, this state is the gravitational vacuum.
Since $\Delta c_{ab}\ne0$, the gravitational vacuum could change before and after the gravitational wave emission.
So the memory effect can be interpreted as the vacuum transition \cite{Strominger:2014pwa,Strominger:2018inf}.
This kind of vacuum transition occurs in many familiar physical systems, notably the compact binary star system \cite{Thorne:1992sdb,Favata:2008ti,Favata:2008yd,Favata:2009ii,Favata:2010zu,Favata:2011qi}.
People also predicted the possibilities of detecting the memory effect by various gravitational wave detectors \cite{Hubner:2019sly,Grant:2022bla,Sun:2022pvh,Gasparotto:2023fcg,Inchauspe:2024ibs,Hou:2024rgo}.

Recently, a different kind of gravitational vacuum configuration was proposed, which is still parity even, but linearly dependent on $u$ \cite{Compere:2018ylh,Freidel:2021fxf}.
This proposal is related to the generalization of the asymptotically flat spacetime, and its symmetry group.
In the standard treatment \cite{Bondi:1962px,Sachs:1962wk,Penrose:1962ij,Penrose:1965am,Wald:1984rg}, the metric of such a spacetime has the Minkowski metric $\eta_{ab}$ as its leading part at the large distance $r$.
In the Bondi-Sachs coordinates $(u,r,\theta,\phi)$, one writes $\eta_{\mu\nu}\ud x^\mu\ud x^\nu=-\ud u^2-2\ud u\ud r+r^2(\ud\theta^2+\sin^2\theta\ud\phi^2)$.
Although a generic asymptotically flat spacetime possesses no symmetry, one may determine a set of diffeomorphisms that preserve the leading order part of the metric at the large distance.
These diffeomorphisms are the asymptotic symmetry transformations, which constitute the famous Bondi-Metzner-Sachs (BMS) group \cite{Bondi:1962px,Sachs:1962wk,Sachs:1962zza}.
It is the semi-direct product of the supertranslation group by the Lorentz group.
Interestingly, the memory effect, or the vacuum transition, is related to the supertranslation transformation.
The initial and final vacuum states could be transformed to each other via a suitable supertranslation, and the magnitude of the memory effect can be computed from the conservation laws associated with the supertranslation \cite{Strominger:2014pwa,Flanagan:2015pxa}.
The memory effect, supertranslation, and the soft graviton theorem \cite{Weinberg:1965s} were also argued to be equivalent to one another \cite{Strominger:2014pwa,He:2014laa,Strominger:2018inf}.

New types of gravitational memory effects were then identified, including the spin memory effect \cite{Pasterski:2015tva} and the center-of-mass memory effect \cite{Nichols:2018qac}.
In order to connect these new memories to the symmetries, trying to follow the similar paradigm, one may want to enlarge the BMS group.
One scheme of the enlargement is to replace the Lorentz group by the Virasoro group, and the symmetry group becomes the extended BMS group \cite{Barnich:2009se,Barnich:2010eb,Barnich:2011ct}.
A second scheme is to generalize the Lorentz group to the diffeomorphism group of the topological 2-sphere, which results in the so-called generalized BMS group \cite{Campiglia:2014yka,Campiglia:2015yka,Campiglia:2020qvc}.
These enlargements not only change the symmetry group, but also modify the spacetime metric.
Indeed, in the case of the extended BMS group, the leading order part of the metric is allowed to have a finite number of singularities \cite{Barnich:2009se,Barnich:2010eb}, while in the case of the generalized BMS group, the leading order metric does not necessarily take the standard form of the Minkowski metric \cite{Campiglia:2014yka}.

The final enlargement that incorporates the mentioned two is the Weyl BMS group \cite{Freidel:2021fxf}.
The group structure is more complicated, including the supertranslation, the Weyl rescaling transformation, and the diffeomorphisms of the topological 2-sphere $\mathbb S^2$.
The spacetime metric also takes a quite general form, as reviewed later.
By studying the transformation properties of the metric under the Weyl BMS symmetry, one can propose a new definition of the vacuum state \cite{Herfray:2020rvq}, for which a non-radiative state with a parity-even shear tensor is a special case.
As in the standard BMS case, if one performs some Weyl BMS transformation to a vacuum state, a different vacuum state is generally obtained \cite{Freidel:2021fxf}.
One can use this method to generate an infinite number of vacuum states starting from a seed vacuum.

For example, if one performs a generic supertranslation to the Schwarzschild spacetime, one obtains a black hole spacetime with some peculiar properties, such as the existence of the so-called supertranslation horizon \cite{Compere:2016hzt}.
Its quasinormal modes were also studied in Ref.~\cite{Hou:2024odb}.
One could also transform the Kerr metric under the action of a Weyl BMS transformation, and discuss the image memory effect associated with the new black hole spacetime \cite{Hou:2026mtu}.
In fact, one does not always have to start with a nontrivial seed vacuum.
It is actually intriguing to use the Minkowski spacetime as the seed, and end up with interesting results \cite{Compere:2018ylh,Flanagan:2023jio}.

Indeed, in Ref.~\cite{Compere:2018ylh}, a new vacuum state was generated from the Minkowski spacetime.
The symmetry transformations involved are the supertranslation and the superboost.
The superboost can be viewed as some particular form of the Weyl rescaling transformation in the Weyl BMS group \cite{Freidel:2021fxf}.
This new vacuum state is characterized by a parity-even shear tensor with a linear dependence on $u$.
The authors also discussed the memory effect, corresponding to the transition between such kind of vacuum states.
The so-called velocity kick (or refraction) memory and new nonlinear displacement memory were identified.
They discovered these memory effects by considering the gravitational impulsive wave, sandwiched between the $u$-dependent vacuum states.
This construction is somewhat artificial, as the spacetime with the impulsive wave is obtained by the cut-and-paste method \cite{penrose1972geometry,nutku1992on}.

The uniformly accelerated black holes pulled by cosmic strings could cause the transition between the $u$-dependent vacuum states, as partially demonstrated in Ref.~\cite{Strominger:2016wns}.
Such a process is described by the C-metric \cite{Weyl:1917gp,Kinnersley:1970zw,bonnor1983cmet,Hong:2003gx}.
This metric is generally not written in the Bondi-Sachs coordinates.
In Ref.~\cite{Strominger:2016wns}, the C-metric was first transformed to the desired coordinate system following the method presented in Ref.~\cite{Sladek:2010wy}.
Then, the authors extracted the news tensor $N_{ab}=\pd_u c_{ab}$, and studied its limiting behaviors at $u\to\pm\infty$.
It turned out that the particular form of $N_{ab}$ at $u\to\pm\infty$ suggests that the C-metric can be obtained by some Weyl BMS transformations.
However, this analysis is not complete.
First, the authors did not study the property of the shear tensor, which was already computed in Ref.~\cite{Sladek:2010wy}.
So one is not quite sure whether the C-metric describes the transition between the $u$-dependent vacuum states.
Second, the authors did not discuss the memory effects encoded in the C-metric, although they uncovered the superboost transition \footnote{``Superrotation'' used in Ref.~\cite{Strominger:2016wns} is actually the superboost in Ref.~\cite{Compere:2018ylh}.}.
In this work, we will complete the analysis.

We will find out that at $u\to\pm\infty$, the spacetime is indeed in the vacuum states, whose shear tensor $c_{ab}$ is parity-even and linear in $u$.
However, $c_{ab}|_{u\to-\infty}\ne c_{ab}|_{u=+\infty}$, which signifies the existence of the memory effect.
Although the C-metric shares the similar form of $c_{ab}|_{u\to\pm\infty}$ to those of the vacua obtained by transforming the Minkowski or the Kerr metric, it is very different in other aspects.
For instance, the metric of the topological 2-sphere is actually the unit round one in the case of the C-metric, while in other vacua, the 2-metric has a Ricci scalar differing from 2.
The method \cite{Tafel:2000bsp,tafelBondiMassTerms2000,Sladek:2010wy} to determine $c_{ab}$ and $N_{ab}$ is based on the conformal completion formalism \cite{Penrose:1962ij,Penrose:1965am,Geroch1977,Ashtekar:1981hw,Wald:1984rg}.
The key step of this method is to find the desired conformal factor $\Omega$.
After that, the retarded time $u$ can be obtained.
Then, $c_{ab}$ and $N_{ab}$ can be extracted from $\nabla_a\nabla_bu$ and $\nabla_a\nabla_b\Omega$, where $\nabla_a$ is the covariant derivative of the conformal metric.
The coordinate transformation to the Bondi-Sachs coordinates can finally be determined, formally, because the C-metric involves some very complicated functions.
This method also gives the Bondi mass aspect, but not the angular momentum aspect \cite{tafelBondiMassTerms2000,Sladek:2010wy}.
So in this work, we will also improve this method.
One improvement is to incorporate the new developments in the field of the asymptotic flat spacetime, mainly, the new form of the vacuum configuration, and the Weyl BMS symmetry.
So we generalize the standard treatment \cite{Penrose:1962ij,Penrose:1965am,Geroch1977,Ashtekar:1981hw,Wald:1984rg}.
Another improvement is to determine the angular momentum aspect in addition to the shear, the news, and the Bondi mass aspect.
This allows more complete analysis of the asymptotic properties of the C-metric.
Then, we study the memory effects encoded in the C-metric by considering two neighboring timelike geodesics near the null infinity.
Their relative distance and velocity are computed by integrating the geodesic deviation equation \cite{Wald:1984rg}.
It turns out that there are also three kinds of memory effects, the familiar displacement memory, the velocity kick memory, and the new nonlinear displacement memory, similar to those identified in Ref.~\cite{Compere:2018ylh}.
We also discuss the transformation properties of these memory effects under the BMS group action.

This paper is organized in the following way.
In Sec.~\ref{sec-cc}, the conformal completion formalism is presented.
There, we first give a formal introduction in Sec.~\ref{sec-cc-intro}, in which the usual treatment is discussed, along with the modifications.
Then, we investigate the asymptotic symmetry within the modified conformal completion formalism in Sec.~\ref{sec-cc-asym}.
And finally, we construct the conformal Bondi-Sachs coordinate system in Sec.~\ref{sec-cc-coord}.
In Sec.~\ref{sec-cmet}, we discuss the C-metric.
It consists of two parts.
Section~\ref{sec-cmet-pro} briefly reviews the properties of the C-metric, and Sec.~\ref{sec-cmet-cf1} is devoted to finding the correct conformal factor following Ref.~\cite{Sladek:2010wy}.
In the next section~\ref{sec-cmet-asym}, we extract the shear, the news, the Bondi mass aspect and the angular momentum aspect of the C-metric.
Based on these, we can uncover the memory effects embedded in the C-metric in Sec.~\ref{sec-mm}, by first analyzing the vacuum transition in Sec.~\ref{sec-vact} and then focusing on the memory effect in Sec.~\ref{sec-cmet-mmef}.
Finally, there is a short conclusion~\ref{sec-conc}.
The abstract index notation will be used, mainly in Sec.~\ref{sec-cc}.
The round brackets enclosing indices mean to take the symmetric part, and the angle brackets denote to take the symmetric and traceless part with respect to the suitable metric.
The units is chosen such that $c=G=1$.

\section{The conformal completion formalism}
\label{sec-cc}

\subsection{The formal introduction}
\label{sec-cc-intro}

In the conformal completion formalism, an asymptotically flat spacetime $(\tilde M,\tilde g_{ab})$ satisfies the following conditions \cite{Wald:1984rg}
\begin{enumerate}
    \item There exists an unphysical spacetime $(M,g_{ab})$ equipped with a conformal metric $g_{ab}$ such that a conformal transformation $\psi:\tilde M\to M$ relates the two manifolds and
          \begin{equation}
              \label{eq-ct}
              g_{ab} = \Omega^2\psi^*\tilde g_{ab},
          \end{equation}
          for some smooth function $\Omega$ defined on $M$, where $\psi^*$ is the pullback map.
          $\Omega$ is the conformal factor.
    \item $\tilde M$ has a boundary $\scri$ in $M$, where $\Omega=0$ and $\nabla_a\Omega\ne0$ with $\nabla_a$ the compatible derivative of $g_{ab}$.
    \item The topology of $\scri$ is $\mathbb S^2\times\mathbb R$.
    \item The Einstein's equation
          \begin{equation}
              \label{eq-einstein}
              \tilde R_{ab}-\frac{1}{2}\tilde g_{ab}\tilde R = 8\pi G\tilde T_{ab},
          \end{equation}
          is satisfied near $\scri$, where $\tilde R_{ab}$ and $\tilde R$ are the Ricci tensor and scalar for $\tilde g_{ab}$, and $\tilde T_{ab}$ is the matter stress-energy tensor.
\end{enumerate}

We will specifically consider the case with $\tilde T_{ab}=0$.
The Einstein's equation is equivalent to \cite{Geroch1977}
\begin{equation}
    \label{eq-cf-eineq}
    \Omega S_{ab}+2\nabla_an_b-fg_{ab}=0,
\end{equation}
where $S_{ab}=R_{ab}-g_{ab}R/6$ is the Schouten tensor of $g_{ab}$,
\begin{equation}\label{eq-def-norm}
    n_a=\nabla_a\Omega,
\end{equation}
is the normal vector to $\scri$, and $f=\Omega^{-1}n_an^a$.
So when one approaches $\scri$, the first term of Eq.~\eqref{eq-cf-eineq} vanishes.
The smoothness of this equation requires that $n_an^a=0$ on $\scri$, so $n_a$ is null and $\scri$ is thus called the null infinity.

The choice of the conformal factor $\Omega$ is actually free.
A new conformal factor $\Omega'$ can be chosen such that
\begin{equation}
    \label{eq-ct-fd}
    \Omega'=\omega\Omega,
\end{equation}
with $\omega$ a smooth function near $\scri$.
Under this residual conformal transformation, the conformal metric becomes
\begin{equation}
    \label{eq-rct-g}
    g'_{ab}=\omega^2g_{ab}.
\end{equation}
Therefore, one can show that
\begin{gather}
    n'_a=\omega n_a+\Omega\nabla_a\omega,\label{eq-rct-n}\\
    f'=\omega^{-1}f+2\omega^{-2}n^a\nabla_a\omega+\omega^{-3}(\nabla^a\omega)\nabla_a\omega.
\end{gather}
This gauge freedom can be utilized to set $f'=0$ on $\scri$.
This is the Bondi gauge condition, which will be imposed in the following discussion.
Under this gauge condition, the conformal Einstein's equation \eqref{eq-cf-eineq} becomes
\begin{equation}
    \label{eq-ect-bg}
    \nabla_an_b\hat=0,
\end{equation}
where $\hat=$ implies the evaluation at $\scri$, but not the restriction.
Therefore, $n^a\equiv g^{ab}n_b$ is a Killing vector field of $g_{ab}$ on $\scri$, and its integral curves are the generators of $\scri$.

Although $n^a$ is intrinsic  to $\scri$, $g_{ab}$ is not.
Take the restriction of $g_{ab}$ to $\scri$, then one obtains an induced metric $q_{ab}$ on $\scri$.
It satisfies
\begin{equation}
    \label{eq-qmet}
    q_{ab}n^b=0.
\end{equation}
Here, the ordinary equality symbol is used, as $q_{ab}$ is naturally defined on $\scri$.
A residual gauge transformation \eqref{eq-rct-g} and \eqref{eq-rct-n} changes them according to
\begin{equation}
    \label{eq-rct-q-n}
    q'_{ab}=\omega^2q_{ab},\quad n'^a=\omega^{-1}n^a.
\end{equation}
In the standard treatment, the pair $(q_{ab},n^a)$ is the zeroth-order structure of $\scri$ \cite{Ashtekar:1981hw,Ashtekar:2014zsa}, and it is universal, in the sense that any asymptotically flat spacetime has it.
Now, in this work, the zeroth-order structure would simply be $n^a$.

The next order structure of $\scri$ is related to a covariant derivative $\sD_a$ that annihilates $q_{ab}$ and $n^a$, i.e.,
\begin{equation}
    \label{eq-dder-pro}
    \sD_a q_{bc}=0,\quad \sD_an^b=0.
\end{equation}
Let us consider the properties of $\sD_a$.
For a particular choice of $q_{ab}$ and $n^a$, there can be multiple $\sD_a$'s that satisfy \eqref{eq-dder-pro}.
Indeed, if there is a second $\hat\sD_a$, it differs from $\sD_a$ by a connection $C^c{}_{ab}$ such that for any covector $\nu_a$ defined on $\scri$,
\begin{equation}
    \label{eq-def-conn}
    (\hat \sD_a-\sD_a)\nu_b=-C^c{}_{ab}\nu_c.
\end{equation}
Thus, the vanishing of $\hat\sD_aq_{ab}$ and $\hat \sD_an^b$ leads to the existence of a symmetric tensor $\Sigma_{ab}$ defined on $\scri$ such that $C^c{}_{ab}=-n^c\Sigma_{ab}$ \cite{Ashtekar:1981hw}.
$\Sigma_{ab}$ is transverse to $n^a$, i.e., $\Sigma_{ab}n^b=0$.
If one chooses a covector $l_a$ on $\scri$ with $n^al_a=1$, then one has
\begin{equation}
    \label{eq-c-sigma}
    \Sigma_{ab}=(\hat\sD_a-\sD_a)l_b.
\end{equation}
$\Sigma_{ab}$ is generally different for various asymptotically flat spacetimes.
Now, one shall consider how $\sD_a$ transforms under Eq.~\eqref{eq-rct-q-n}.
It can be checked that \cite{Wald:1984rg}
\begin{equation}
    \sD'_a\nu_b=\sD_a\nu_b-2\omega^{-1}\nu_{(a}\sD_{b)}\omega+\omega^{-1}q_{ab}\omega^c\nu_c,
\end{equation}
where $\omega^a$ is the restriction of $\nabla^a\omega$ to $\scri$.
Let $\omega=1+\Omega k$ for some function $k$, then this residual conformal transformation preserves $q_{ab}$ and $n^a$, but
\begin{equation}
    \label{eq-rct-sd}
    \sD'_a\nu_b=\sD_a\nu_b+k q_{ab}n^c\nu_c.
\end{equation}
Note that the difference is proportional to $q_{ab}$.
Since this difference is due to the conformal gauge transformation, $\hat\sD_a$ is said to be equivalent to $\sD_a$ if $\Sigma_{ab}\propto q_{ab}$.
One thus takes the equivalence class $\{\sD_a\}$ as the first-order structure of $\scri$.
The difference between $\{\hat\sD_a\}$ and $\{\sD_a\}$ is measured by the traceless part of $\Sigma_{ab}$, i.e.,
\begin{equation}
    \label{eq-def-sig}
    \sigma_{ab}=\Sigma_{ab}-\frac{1}{2}q_{ab}q^{cd}\Sigma_{cd}.
\end{equation}
Although the zeroth-order structure is universal, the first-order structure is not.
By Eq.~\eqref{eq-c-sigma}, $\Sigma_{ab}$ measures the difference between two covariant derivatives $\sD_a$ and $\hat\sD_a$.
If one chooses a particular $\mathring{\sD}_a$ such that $\mathring{\sD}_al_b=0$, then the difference between any $\sD_a$ and $\mathring{\sD}_a$ is just
\begin{equation}
    \label{eq-fix-sigma}
    \Sigma_{ab}=\sD_al_b.
\end{equation}
$\mathring{\sD}_a$ is said to be a trivial covariant derivative, and in the following, we will simply take $\Sigma_{ab}$ to be the one measured relative to $\mathring{\sD}_a$.
$\Sigma_{ab}$ is highly related to the foliation of $\scri$.
In fact, if one chooses a foliation of $\scri$ with each cross section penetrated by each generator once, then $l_a=\pd_au$ with $u$ the level function.
So $\Sigma_{ab}=\sD_a\sD_bu$.
One could also show that $n^a\hat=(\pd_u)^a$.

In fact, $\sD_a$ can be induced from $\nabla_a$ of the unphysical metric $g_{ab}$.
For that, a projector operator on $\scri$ is needed, which is given by
\begin{equation}
    \label{eq-def-proj}
    \Pi^a{}_b=\delta^a_b-l^an_b,
\end{equation}
where $l^a=g^{ab}l_b$.
Then, for any covector $\nu_a$ and vector $\mu^a$ intrinsic to $\scri$, one has
\begin{equation}\label{eq-def-sd}
    \sD_a\nu_b=\Pi^c{}_a\Pi^d{}_b\nabla_c\nu_d,\quad \sD_a\mu^b=\Pi^c{}_a\Pi^b{}_d\nabla_c\mu^d,
\end{equation}
where $\Pi^a{}_b\nu_a=\nu_b$, and $\Pi^a{}_b\mu^b=\mu^a$.
Then, the induced metric $q_{ab}$ is simply
\begin{equation}
    \label{eq-q-proj}
    q_{ab}=\Pi^c{}_a\Pi^d{}_b g_{cd}=g_{ab}-l_an_b-n_al_b,
\end{equation}
and its inverse is $q^{ab}=\Pi^c{}_a\Pi^b{}_dg^{cd}$.
It is easy to check that $\sD_a$ defined in this way satisfies \eqref{eq-dder-pro}.

The second-order structure is the news tensor $N_{ab}$.
In order to introduce it, one needs the Riemann tensor of $\sD_a$, defined by
\begin{equation}
    \label{eq-def-rie}
    \sD_{[a}\sD_{b]}\nu_c=\frac{1}{2}\scR_{abc}{}^d\nu_d.
\end{equation}
$\scR_{abc}{}^d$ is nothing but
\begin{equation}
    \scR_{abc}{}^d=\Pi^e{}_a\Pi^f{}_b\Pi^g{}_cR_{efg}{}^h\Pi^d{}_h,
\end{equation}
where $R_{abc}{}^d$ is the Riemann tensor of $g_{ab}$.
Since the Weyl tensor $C_{abc}{}^d$ of $g_{ab}$ vanishes on $\scri$ \cite{Geroch1977},
\begin{equation}
    R_{abc}{}^d\hat=g_{c[a}S_{b]}{}^d+S_{c[a}\delta_{b]}{}^d.
\end{equation}
Then, one can write $\scR_{abc}{}^d$ in the following way,
\begin{equation}
    \label{eq-rie-s}
    \scR_{abc}{}^d=q_{c[a}\cS_{b]}{}^d+\cS_{c[a}\Pi^d{}_{b]},
\end{equation}
where $\cS_a{}^b=\Pi^c{}_aS_c{}^d\Pi^b{}_d$, $\cS_{ab}=\Pi^c{}_a\Pi^d{}_bS_{cd}$, and $\cS_{ab}=q_{bc}\cS_a{}^c$.
Define $\scR_{abcd}=q_{de}\scR_{abc}{}^e$.
Then, introduce $\scR_{ab}=q^{cd}\scR_{acbd}$ and $\scR=q^{ab}\scR_{ab}$.
$\scR$ is actually the curvature scalar of $q_{ab}$.
$\cS_a{}^b$ also satisfies \cite{Ashtekar:1981hw}
\begin{equation}
    \label{eq-cs-pro}
    \cS_b{}^an^b=(\cS_b{}^b-\scR)n^a,\quad \cS_{ab}q^{ab}=\scR.
\end{equation}
In the standard treatment, the news tensor $N_{ab}$ is given by the difference between $\cS_{ab}$ and a tensor $\rho_{ab}$ satisfying  \cite{Geroch1977},
\begin{equation}
    \rho_{ab}n^b=0,\quad q^{ab}\rho_{ab}=\scR,\quad \sD_{[a}\rho_{b]c}=0.
\end{equation}
Then, it is transverse $N_{ab}n^b=0$, and traceless $q^{ab}N_{ab}=0$.
In the current work, $N_{ab}$ will be simply given by the traceless part of $\cS_{ab}$,
\begin{equation}
    \label{eq-def-news}
    N_{ab}=\cS_{ab}-\frac{1}{2}q_{ab}\scR=\cS_{\langle ab\rangle}.
\end{equation}
The conformal Einstein's equation \eqref{eq-cf-eineq} can be used to compute $N_{ab}$ in a different way.
Under the Bondi gauge condition, $f\hat=0$, so there exists a smooth function $\Xi$ such that $f=\Omega\Xi$.
Divide Eq.~\eqref{eq-cf-eineq} by $\Omega$ and take the restriction to $\scri$, resulting in
\begin{equation}
    \label{eq-c-news}
    \cS_{ab}=\bar\cS_{ab}+\Xi q_{ab},\quad \bar\cS_{ab}\equiv-2\Omega^{-1}\Pi^c{}_a\Pi^d{}_b\nabla_cn_d.
\end{equation}
Thus, $N_{ab}$ is the traceless part of $\bar\cS_{ab}$.
It is also related to $\sigma_{ab}$ in the following way \cite{Hou:2020wbo}
\begin{equation}
    \label{eq-n-sig}
    N_{ab}=-2\lie_n\sigma_{ab},
\end{equation}
where $\lie_n$ is the Lie derivative along $n^a$ and $\lie_n\equiv n^a\sD_a$.

The third-order structure can be extracted from the Weyl tensor $C_{abcd}$ of the unphysical metric $g_{ab}$.
As mentioned earlier, it vanishes on $\scri$, so define
\begin{equation}
    \label{eq-def-ks}
    \cK^{ab}=-4\Omega^{-1}C^{acbd}n_cn_d,\; {}^*\cK^{ab}=-4\Omega^{-1}{}^*C^{acbd}n_cn_d.
\end{equation}
Here, ${}^*C_{abcd}$ is the Hodge dual of $C_{abcd}$ \cite{Wald:1984rg}.
They satisfy $\cK^{ab}n_b\hat={}^*\cK^{ab}n_b\hat=0$, so they are intrinsic to $\scri$.
If $\epsilon_{abc}$ is the volume element of $\scri$ such that the spacetime volume element is $\epsilon_{abcd}=4\epsilon_{[abc}n_{d]}$, then one can find that \cite{Geroch1977,Ashtekar:1981hw}
\begin{equation}
    \label{eq-kk-dual}
    q_{ac}\cK^{cb}=-\epsilon_{acd}n^d{}^*\cK^{cb},\; q_{ac}{}^*\cK^{cb}=\epsilon_{acd}n^d\cK^{cb}.
\end{equation}
In addition, $\cK^{ab}$ and ${}^*\cK^{ab}$ are both symmetric and traceless.
It can be shown that \cite{Geroch1977}
\begin{subequations}
    \begin{gather}
        \sD_{[a}\cS_{b]}{}^c=\frac{1}{4}\epsilon_{abd}{}^*\cK^{dc},\label{eq-ssk}\\
        \sD_b\cK^{ab}=\sD_b{}^*\cK^{ab}=0.
    \end{gather}
\end{subequations}
Due to the first equation, one may think of $\cS_{a}{}^b$ as a potential of ${}^*\cK^{ab}$.
In the standard treatment, the gravitational vacuum is defined as the state with $N_{ab}=0$ and ${}^*\cK^{ab}=0$ \cite{Ashtekar:1981hw}.
Here, we will generalize this concept, and call the state with
\begin{equation}
    \label{eq-def-vac}
    \cK^{ac}q_{cb}=0,
\end{equation}
the vacuum.
Due to Eq.~\eqref{eq-kk-dual}, for the gravitational vacuum,
\begin{equation}
    \label{eq-gvac-s}
    n^b\sD_{[a}\cS_{b]}{}^c=0.
\end{equation}
Lowering $c$ with $q_{cd}$, and using the properties of $\rho_{ab}$, one finds that
\begin{equation}
    \label{eq-gvac-news}
    \lie_nN_{ab}=0.
\end{equation}
Then, one contracts the both sides of Eq.~\eqref{eq-ssk} with $q^{be}q_{ce}$ to get
\begin{equation}
    \label{eq-gvac-2}
    q^{bc}\sD_{[a}\cS_{b]c}=0,
\end{equation}
which is rewritten as
\begin{equation}
    \label{eq-gvac-3}
    \frac{1}{2}\sD_a\scR-q^{bc}\sD_bN_{ac}=0.
\end{equation}
Equations~\eqref{eq-gvac-news} and \eqref{eq-gvac-3} will be shown to be in consistent with more recent works \cite{Compere:2016jwb,Compere:2018ylh,Freidel:2021fxf}.

In addition to these quantities, there are more intrinsic tensor fields on $\scri$.
The relevant ones are
\begin{subequations}
    \begin{gather}
        \cM\hat=\Omega^{-1}\cC_{abcd}n^al^bn^cl^d =-\frac{1}{4}\cK_{ab}l^al^b,\\
        \cJ_a\hat=\Omega^{-1}\cC_{bcde}\Pi^b{}_al^cl^dn^e,\\
        \cQ_a\hat=\Omega^{-1}\cC_{cdeb}n^cl^dn^e\Pi^b{}_a,\\
        \cP_{ab}\hat=\Omega^{-1}\cC_{cedf}\Pi^{c}{}_an^e\Pi^d{}_bl^f,
    \end{gather}
\end{subequations}
with $\cM=-n^a\cJ_a$, and $\cQ_a=-\cP_{ab}n^b$.
$\cM$ is the covariant mass aspect, and $q^b_a\cJ_b$ is the angular momentum aspect.
Using the following equations \cite{Geroch1977}
\begin{equation}
    \label{eq-dics}
    \nabla^d(\Omega^{-1}\cC_{abcd})=0,\quad \nabla_{[a}(\Omega^{-1}\cC_{bc]de})=0,
\end{equation}
one can derive
\begin{subequations}
    \label{eq-evos-cc}
    \begin{gather}
        \label{eq-evo-m-cc}
        \lie_n\cM\hat         =-\sD_a\cQ^a-\frac{1}{4}\sigma^{ab}\cK_{ab},\\
        \lie_n\cJ_a\hat=2\sD_a\cM-\frac{1}{2}\Sigma_{ab}\cK^{bc}l_c+\sD^b\cP_{ab}.\label{eq-cucs-cs-ang}
    \end{gather}
\end{subequations}
One can show that Eq.~\eqref{eq-evo-m-cc} is equivalent to the evolution equation of the Bondi mass aspect.
If one contracts Eq.~\eqref{eq-cucs-cs-ang} with $n^a$, one gets an identity.
Instead, if one contracts Eq.~\eqref{eq-cucs-cs-ang} with $q^a_c$, one obtains an equivalent form of the evolution equation of the angular momentum aspect.

As discussed above, $N_{ab}$ is the traceless part of $\bar\cS_{ab}$, referring to Eq.~\eqref{eq-c-news}.
Let us consider when it is naturally traceless.
For that, consider
\begin{equation}
    \begin{split}
        l^an^b\nabla_an_b= & \frac{1}{2}l^a\nabla_a(n_an^a)                                                  \\
        =                  & \frac{1}{2}l^a\nabla_a(\Omega^2\Xi)=\Omega\Xi+\frac{\Omega^2}{2}l^a\nabla_a\Xi.
    \end{split}
\end{equation}
Since
\begin{equation}
    \Omega^{-1}g^{ab}\nabla_an_b=\Omega^{-1}q^{ab}\nabla_an_b+2\Omega^{-1}l^an^b\nabla_an_b,
\end{equation}
so when $\bar\cS_{ab}$ is traceless on $\scri$, i.e., $\Omega^{-1}q^{ab}\nabla_an_b\hat=0$,
\begin{equation}
    \label{eq-ooxi}
    \Omega^{-1}g^{ab}\nabla_an_b\hat=2\Xi=2\Omega^{-2}g^{ab}n_an_b.
\end{equation}
In this case, $N_{ab}\hat=\bar\cS_{ab}$.
This explains why the authors required Eq.~\eqref{eq-ooxi} with $\Xi=1$ in Refs.~\cite{Tafel:2000bsp,Sladek:2010wy}.

\subsection{The asymptotic symmetry}
\label{sec-cc-asym}

The asymptotic symmetry is the diffeomorphism that preserves some aspects of the asymptotic behavior of the physical metric $\tilde g_{ab}$.
For the asymptotically flat spacetime, such diffeomorphism is required to keep $\scri$  null.
Consider under an infinitesimal coordinate transformation associated with a vector field $\xi^a$, $\tilde g_{ab}$ shall transform as
\begin{equation}
    \label{eq-id-pg}
    \Omega^2\lie_\xi \tilde g_{ab}=\lie_\xi g_{ab}-2Wg_{ab}=2\chi_{ab},
\end{equation}
where $\chi_{ab}$ is some tensor, and $W=\Omega^{-1}\xi^an_a$.
One requires the smoothness of $\chi_{ab}$ near $\scri$, and so $\xi^a$ shall be tangent to $\scri$.
One can also compute
\begin{equation}
    \label{eq-id-pn}
    \lie_\xi n^a=-Wn^a-\chi^{ab}n_b+\Omega g^{ab}\nabla_bW.
\end{equation}
Now, to declare that $\xi^a$ generates the asymptotic symmetry, one demands that $\chi^{ab}n_b=0$ on $\scri$ \footnote{In fact, in order to require $\xi^a$ is a symmetry, $\chi^{ab}n_b\hat= W'n^a$ for some $W'$ is enough. But this would lead to a much larger symmetry group, which complicates the discussion and is unnecessary.}, so
\begin{equation}
    \label{eq-def-sxi}
    \lie_\xi n^a\hat=-Wn^a,
\end{equation}
noting the evaluation on $\scri$.
With the foliation of $\scri$ and the covector field $l_a$, one can decompose $\xi^a$,
\begin{equation}
    \label{eq-xi-dec}
    \xi^a\ddot=\tau n^a+Y^a,
\end{equation}
where $\tau\hat=\xi^al_a$, and $Y^an_a\hat=Y^al_a\hat=0$.
As one can see, $Y^a$ is a vector field tangent to $\scri$ and the constant-$u$ cross section.
Therefore, $Y^a$ is actually Lie-dragged by $n^a$, i.e.,
\begin{equation}
    \label{eq-lny}
    \lie_nY^a=0.
\end{equation}
This, together with Eq.~\eqref{eq-def-sxi}, implies
\begin{equation}
    \label{eq-lntau}
    \lie_n\tau\hat=W.
\end{equation}
where $T$ is an integration function on $\scri$, and $\lie_nT=0$.
To simplify the discussion, assume $\lie_nW\hat=0$, then, integrating the above equation leads to
\begin{equation}
    \label{eq-tau-tw}
    \tau=T+uW,
\end{equation}
with $\lie_nT\hat=0$.
Therefore, one has
\begin{equation}
    \label{eq-xi-dec-f}
    \xi^a\hat=(T+uW)n^a+Y^a.
\end{equation}
The vector $\xi^a$ takes exactly the same form as the Weyl BMS generator introduced in Ref.~\cite{Freidel:2021fxf}.
So $T$ induces the supertranslation, $W$ generates the Weyl rescaling transformation, and $Y^a$ causes the diffeomorphism on the topological 2-sphere.
One can work out the Lie brackets.
Let $\xi^a_1$ and $\xi^a_2$ be two generators given by $(T_i,W_i,Y^a_i)$ ($i=1,2$).
Then, their Lie derivative evaluated on $\scri$ gives the Lie bracket $\xi^a_3\hat=[\xi_1,\xi_2]^a$.
Explicitly, one has \cite{Freidel:2021fxf}
\begin{gather}
    Y^a_{3}=[Y_1,Y_2]^a,\\
    W_{3}=Y_1^a\sD_aW_2-Y_2^a\sD_aW_1,\\
    T_{3}=Y_1^a\sD_aT_2-Y_2^a\sD_aT_1+W_2T_1-W_1T_2.
\end{gather}
Therefore, the Weyl BMS algebra is
\begin{equation}
    \label{eq-wbms-la}
    \mathfrak{wbms}=(\mathfrak{Diff}(\mathbb S^2)\roplus \mathfrak w)\roplus\mathfrak s,
\end{equation}
where $\roplus$ denotes the semi-direct sum, $\mathfrak{Diff}(\mathbb S^2)$ is the Lie algebra of the diffeomorphism group of $\mathbb S^2$, $\mathfrak w$ of the Weyl rescaling group, and $\mathfrak s$ of the supertranslation group.

In the standard treatment, the asymptotic symmetry of the asymptotically flat spacetime is the diffeomorphism that preserves the tensor $q_{ab}n^cn^d$ on the null infinity \cite{Geroch1977}.
This requires $\chi_{ab}=\order{\Omega}$.
Usually, one can make use of the residual conformal transformation to set $q_{ab}$ to be the unit round metric, and $\xi^a$ belongs to the celebrated BMS symmetry group \cite{Bondi:1962px,Sachs:1962wk,Sachs:1962zza}.
This group is a semi-direct product of the supertranslation group by the Lorentz group.
The generator is given by Eq.~\eqref{eq-xi-dec-f} with $W=\sD_aY^a/2$, that is, $W$ is completely determined by $Y^a$.
$Y^a$ further satisfies
\begin{equation}
    \label{eq-ypro}
    \sD_{(a}Y_{b)}=\frac{1}{2}q_{ab}\sD_cY^c,
\end{equation}
with $Y_a=q_{ab}Y^b$.
One takes $Y^a$ smooth on $\scri$, then $Y^a$ generates the Lorentz transformation.
In particular, the spatial rotation is generated by $Y^a$ with $W=0$, and the boost is generated by $Y^a$ with $W\neq0$.
More recent developments enlarged the asymptotic symmetry group.
One enlargement is to allow $Y^a$ to generate the local conformal transformation of the unit round metric.
In this case, it is also permitted that $T$ is singular at a finite number of points on the unit 2-sphere.
This gives the extended BMS group \cite{Campiglia:2014yka,Campiglia:2015yka,Campiglia:2020qvc}.
A different enlargement is to abandon the preference for the conformal transformation of the 2-metric, and choose $Y^a$ to generate the arbitrary diffeomorphism of the topological 2-sphere.
Then, one gets the generalized BMS group \cite{Campiglia:2014yka,Campiglia:2015yka,Campiglia:2020qvc}.
It turns out that the generalized BMS symmetry preserves a different tensor, i.e., $\epsilon_{abc}n^dn^en^f$ on $\scri$ \cite{Campiglia:2014yka,Chandrasekaran:2018aop,Chandrasekaran:2021vyu}.
In the extended/generalized BMS cases, $W=\sD_aY^a/2$, too.
One may say that $Y^a$ generates the super-Lorentz transformation.
If $W=0$, the super-Lorentz transformation is specifically called the superrotation, and if $W\neq0$, it is called the superboost.
The final enlargement relevant to the current discussion is the Weyl BMS group \cite{Freidel:2021fxf}, already presented in the previous paragraph.
Its elements preserve $n^a$ up to a factor \cite{Chandrasekaran:2018aop,Chandrasekaran:2021vyu}, as demonstrated in Eq.~\eqref{eq-def-sxi}.

Although one could further work out the action of $\xi^a$ on quantities, e.g., $q_{ab}$, $c_{ab}$, or $N_{ab}$, within the conformal completion formalism \cite{Hou:2020wbo}, which is quite abstract, we now turn to the coordinate language.
We will construct the conformal Bondi-Sachs coordinates $(u,\Omega,\theta,\phi)$, and express various quantities in this coordinate system.
We will also discuss the action of $\xi^a$ on these quantities, and finally, motivate a possible configuration of the gravitational vacuum.

\subsection{The conformal Bondi-Sachs coordinates}
\label{sec-cc-coord}

A coordinate system can be constructed on $\scri$ as follows.
Let the integral curves of $n^a$ be parameterized by $u$ so that $n^a=(\pd/\pd_u)^a$.
Choose a cross section $\mathscr C_0$ of $\scri$ such that each integral curve of $n^a$ crosses it once and only once.
Since $\sC$ is a topological 2-sphere, one can choose two angles $x^A=\theta,\phi$ as the coordinates.
Then, one propagates $\theta$ and $\phi$ on $\mathscr C_0$ to $\scri$ by the flow of $n^a$, such that $n^a\nabla_ax^A=0$.
In this coordinate system, $q_{ab}$ can be written as
\begin{equation}
    \label{eq-q-uxa}
    q_{ab}=q_{AB}(\ud x^A)_a(\ud x^B)_b.
\end{equation}
One could further set up a coordinate system near $\scri$.
On each cross section $\sC_u$ with a specific $u$ of $\scri$, one chooses null vectors $l^a$ such that $l^an_a\hat=1$.
Then, one can determine null geodesics emanating from $\scri$ with the initial tangents $l^a=g^{ab}l_b$.
These null geodesics are parameterized by $\Omega$.
Now, $u$ and $x^A$ are extended into the interior of $M$, such that $l^a\nabla_au=l^a\nabla_ax^A=0$.
In fact, the previously introduced covector $l_a$ can be set to $\nabla_au$ on $\scri$.
Therefore,
\begin{equation}
    \label{eq-g-uu-ua}
    g^{uu}=g^{ab}\nabla_au\nabla_bu=0,\; g^{uA}=g^{ab}\nabla_au\nabla_bx^A=0.
\end{equation}
This leads to
\begin{equation}
    \label{eq-gdd-pro}
    g_{\Omega\Omega}=g_{\Omega A}=0.
\end{equation}
On $\scri$, the Bondi gauge condition $f=n^an_a/\Omega\hat=0$ is satisfied, which means that
\begin{equation}
    \label{eq-g-nn}
    g^{\Omega\Omega}=g^{ab}\nabla_a\Omega\nabla_b\Omega=\order{\Omega^2}.
\end{equation}
At the same time, $n^a\nabla_ax^A\hat=0$, so
\begin{equation}
    \label{eq-g-na}
    g^{\Omega A}=g^{ab}\nabla_a\Omega\nabla_bx^A\hat=0.
\end{equation}
$l^an_a\hat=1$ is equivalent to $g^{u\Omega}\hat=1$.
In addition, $g_{AB}\hat=q_{AB}$.

So one may introduce smooth functions $\Lambda,\Xi,\Gamma^A,h_{AB}$ on $M$ such that
\begin{gather}
    g^{u\Omega}=e^{2\Omega\Lambda},\quad g^{\Omega\Omega}=\Omega^2\Xi,\label{eq-goo-xi}\\
    g^{\Omega A}=\Omega\Gamma^A,\quad g_{AB}=q_{AB}+\Omega h_{AB}.
\end{gather}
Then, one has
\begin{subequations}
    \label{eq-cmet}
    \begin{gather}
        g_{uu}=\Omega^2e^{-4\Omega\Lambda}(-\Xi+g_{AB}\Gamma^A\Gamma^B),\\
        g_{u\Omega}=e^{-2\Omega\Lambda},\\
        g_{uA}=-\Omega e^{-2\Omega\Lambda}g_{AB}\Gamma^B.
    \end{gather}
\end{subequations}
One may further require
\begin{equation}
    \label{eq-det-c}
    \det(g_{AB})=\det(q_{AB}),
\end{equation}
then, $(u,\Omega,x^A)$ can be called the conformal Bondi-Sachs coordinate system.

The conformal Einstein's equation \eqref{eq-cf-eineq} demands that
\begin{subequations}
    \label{eq-cmfs}
    \begin{gather}
        g_{AB}=q_{AB}+\Omega c_{AB}+\order{\Omega^2},\\
        \Lambda=\Omega\frac{c_{AB}c^{AB}}{32}+\order{\Omega^2},\\
        \Xi=\frac{\scR}{2}-2\Omega M+\order{\Omega^2},\label{eq-goo-xis}\\
        \Gamma^A=-\frac{\Omega}{2}\sD^Bc_{AB}+\Omega^2 \left(-\frac{2}{3}N^A+\frac{1}{8}c^{BC}\sD^Ac_{BC}\right.\nonumber\\
        \left.+\frac{1}{2}c^{AB}\sD^Cc_{BC}\right)+\order{\Omega^3}.
    \end{gather}
\end{subequations}
Here, $c_{AB}$, $M$ and $N^A$ are some functions of $u$ and $x^A$.
The capital Latin indices are lowered and raised by $q_{AB}$ and its inverse $q^{AB}$, respectively.
If one makes the coordinate transformation $r=1/\Omega$, and multiplies $g_{ab}$ by $r^2$, then one obtains the physical metric $\tilde g_{ab}$ in the Bondi-Sachs coordinate system $(u,r,x^A)$.
$\tilde g_{ab}$ actually takes the same form as Eq.~(2.22) of Ref.~\cite{Freidel:2021fxf} or Eq.~(1) of Ref.~\cite{Hou:2026mtu}.
So $c_{AB}$ is the shear tensor, which is symmetric and traceless with respect to $q_{AB}$.
In fact, if one makes use of Eqs.~\eqref{eq-fix-sigma}, \eqref{eq-def-proj}, and \eqref{eq-def-sd}, one finds that the angular part $\Sigma_{AB}$ is naturally traceless, and it is just $c_{AB}/2$.
$M$ is the Bondi mass aspect, and $N^A$ is the angular momentum aspect.
Indeed, the conformal Einstein's equation \eqref{eq-cf-eineq} leads to the evolution equations
\begin{subequations}
    \label{eq-evos}
    \begin{gather}
        \label{eq-evo-m}
        \pd_uM=-\frac{1}{8}N_{AB}N^{AB}-\frac{1}{4}\sD_A\sD_BN^{AB}+\frac{1}{8}\sD^2\scR,\\
        \pd_uN_A=\sD_AM+\frac{1}{2}\sD^B\sD_{[A}\sD^Cc_{B]C}+\frac{1}{4}c_{AB}\sD^B\scR\nonumber\\
        -\frac{1}{4}\sD^C(c_{AB}N^B_C)-\frac{1}{2}c_{AB}\sD_CN^{BC},\label{eq-evo-na}
    \end{gather}
\end{subequations}
where $\sD^2=\sD_A\sD^A$, and $N_{AB}=-\pd_uc_{AB}$ is the news tensor.
These evolution equations are consistent with Eqs.~\eqref{eq-evo-m-cc} and \eqref{eq-cucs-cs-ang}.
Once one specifies $q_{AB}$, $c_{AB}$, and the initial values of  $M$, and $N_A$ on a cross section of $\scri$, one can integrate the evolution equations to obtain  $M$, and $N_A$ on the whole $\scri$.

The Weyl tensor of the unphysical metric can also be computed, which has been relegated into Appendix~\ref{sec-weyl}.
It can be shown that $K^{ab}$ has the following components,
\begin{subequations}
    \begin{gather}
        K^{uu}=-{4}\lim_{\Omega\to0}\Omega^{-1}C_{u\Omega u\Omega},\\
        K^{uA}=-{4}\lim_{\Omega\to0}\Omega^{-1}q^{AB}C_{\Omega uBu},\\
        K^{AB}=-{4}\lim_{\Omega\to0}\Omega^{-1}q^{AC}q^{BD}C_{uCuD}.
    \end{gather}
\end{subequations}
Therefore, the gravitational vacuum as defined by Eq.~\eqref{eq-def-vac} is the one with
\begin{equation}
    \label{eq-def-vac-bs}
    \dot N_{AB}=0,\quad \frac{1}{2}\sD_A\scR-\sD^BN_{AB}=0.
\end{equation}
This agrees with the definition given in Ref.~\cite{Freidel:2021fxf}.
Furthermore, if the covariant mass aspect
\begin{equation}
    \label{eq-cvms-f}
    \mcM=M-\frac{1}{8}N_{AB}c^{AB}=0,
\end{equation}
the vacuum is called flat.

The generator $\xi^a$ is given by
\begin{equation}
    \label{eq-xi-cbs}
    \xi^u\hat=T+uW,\quad \xi^A\hat=Y^A,
\end{equation}
with $T=T(x^A)$, $W=W(x^A)$ and $Y^A=Y^A(x^B)$.
This determines $\xi^a$ at the order $\order{\Omega^0}$.
The higher order corrections can be obtained by computing $\lie_\xi g_{\mu\nu}$ which is required to respect Eq.~\eqref{eq-cmfs}.
Then, one has
\begin{subequations}
    \begin{gather}
        \xi^u=T+uW,\\
        \xi^A=Y^A-\Omega \sD^A\tau+\order{\Omega^2},\\
        \xi^\Omega=\Omega W-\frac{\Omega^2}{2}\sD^2\tau+\order{\Omega^2}.
    \end{gather}
\end{subequations}
As discussed in the previous subsection, $W$ is independent of $Y^A$ in the Weyl BMS group.
If $Y^A$ represents the generator of the (super-)Lorentz transformation, $W=\sD_AY^A/2$.
A superrotation is generated by $Y^A$ with $W=0$, and a superboost is generated by $Y^A$ with $W\neq0$.
One can work out the transformation properties of $q_{AB}$ and $c_{AB}$ as follows,
\begin{gather}
    \delta_\xi q_{AB}=(\lie_Y-2W)q_{AB},\label{eq-dxq}\\
    \delta_\xi c_{AB}=(\tau\pd_u+\lie_Y-W)c_{AB}-2\sD_{\langle A}\sD_{B\rangle}\tau.
\end{gather}
The transformation rules of $M$ and $N_A$ can be looked up in Ref.~\cite{Freidel:2021fxf}, which are complicated.

The finite Weyl BMS transformation can also be derived \cite{Freidel:2021fxf,Flanagan:2023jio,Hou:2026mtu}, which relates the old coordinates $(u,\Omega,x^A)$ to the new $(\tdu,\tilde\Omega,\tilde x^A)$,
\begin{subequations}
    \label{eq-f-wbms-1}
    \begin{gather}
        \tdu=\mcG-\frac{\Omega}{2}e^{-\mcW}\sD_A\mcG\sD^A\mcG+\order{\Omega^2},\\
        \tilde x^A=\Upsilon^A(x^B)-\Omega e^{-\mcW}\jac^A_B\sD^B\mcG+\order{\Omega^2},\\
        \tilde\Omega=e^{\mcW}\Omega-\frac{\Omega^2}{2}e^{-\mcW}\sD^2\mcG+\order{\Omega^3},
    \end{gather}
\end{subequations}
where $\mcG=\mcT+ue^\mcW$ with $\mcT$ and $\mcW$ viewed as functions of $x^A$, and $\jac^A_B=\pd \Upsilon^A/\pd x^B$.
$\mcT$ represents the finite supertranslation, $\mcW$ describes the finite Weyl rescaling, and $\Upsilon^A$ is the finite diffeomorphism on $\mathbb S^2$.
Under the transformation, $q_{AB}$ and $c_{AB}$ transform to \cite{Chrusciel:1993hx,Flanagan:2023jio,Hou:2026mtu}
\begin{subequations}
    \begin{gather}
        \tilde q_{AB}(\tilde x)=e^{2\mcW}\ijac^C_A\ijac^D_B q_{CD}(x),\label{eq-idxq}\\
        \begin{split}
            \label{eq-trs-sh}
            \tilde c_{AB}(\tdu,\tilde x)= & e^\mcW \ijac^C_A\ijac^D_B c_{CD}(u,x)
            +2\tsD_{\langle A}\tsD_{B\rangle}\mcT                                                          \\
                                          & +2(\tdu-\mcT)e^{-\mcW}\tsD_{\langle A}\tsD_{B\rangle}e^{\mcW},
        \end{split}
    \end{gather}
\end{subequations}
where $\ijac^A_B=\pd x^A/\pd\Upsilon^B$.
One could also work out the transformation rule of $\scR$, given by
\begin{equation}
    \label{eq-fwbms-scr}
    \tilde\scR=e^{-2\mcW}(\scR-\sD^2\mcW).
\end{equation}
Taking the determinant of Eq.~\eqref{eq-idxq}, one gets
\begin{equation}
    \label{eq-rbms-y}
    e^{2\mcW}=|\det(\jac_A^B)|\sqrt{\frac{\tilde q}{q}},
\end{equation}
where $\tilde q$ and $q$ represent the determinants of $\tilde q_{AB}$ and $q_{AB}$, respectively.
Note that the above relation does not necessarily imply that $\mcW$ is related to $\Upsilon^A$.
Indeed, one can further apply a $\mathbb S^2$-diffeomorphism, which changes both $\jac^B_A$ and $\tilde q_{AB}$ without affecting $\mcW$.

The form of Eq.~\eqref{eq-trs-sh} suggests a possible vacuum configuration with the following shear tensor
\begin{equation}
    \label{eq-vsh}
    \mathring c_{AB}=2\rsD_{\langle A}\rsD_{B\rangle}\mcC-(u-\mcC)\mathring N_{AB},
\end{equation}
and the news tensor $\mathring N_{AB}$ is
\begin{equation}
    \label{eq-vnews}
    \mathring N_{AB}=-2e^{-\mcB}\rsD_{\langle A}\rsD_{B\rangle}e^\mcB,
\end{equation}
where $\rsD_A$ is now the covariant derivative of an appropriate 2-metric $\mathring q_{AB}$.
Apparently, $\mathring N_{AB}$ satisfies the first relation of Eq.~\eqref{eq-def-vac-bs}.
If $\scR=\mathring\scR\equiv 2(e^{-2\mcB}-\rsD^2\mcB)$, then the second relation of Eq.~\eqref{eq-def-vac-bs} is also satisfied \cite{Hou:2026mtu}.
Generally, $\mathring q_{AB}$ is not the unit round metric.
One could also work out that $\mathring M$ shall be a linear function of $u$, and $\mathring N_A$ a quadratic function of $u$, so that
\begin{gather}
    \pd_u\mathring M=-\frac{1}{8}\mathring N_{AB}\mathring N^{AB},\\
    \pd_u\mathring N_A=\rsD_A\mathring M+\frac{1}{2}\rsD^B\rsD_{[A}\rsD^C\mathring c_{B]C}-\frac{1}{4}\rsD^C(\mathring c_{AB}\mathring N^B_C).
\end{gather}
Previously, the similar vacuum configurations were also identified.
For example, one could start with the Minkowski metric and perform a suitable coordinate transformation to obtain a new form of metric whose shear and news have the same forms as Eqs.~\eqref{eq-vsh} and \eqref{eq-vnews}, respectively \cite{Compere:2018ylh,Flanagan:2023jio}.
In Ref.~\cite{Compere:2018ylh}, $\mcC$ is called the supertranslation field, and $-2\mcB$ is the superboost field.
In the current work, we will not directly call $\mcB$ the superboost field.
Since it is related to the Weyl rescaling transformation, we will call it the \emph{Weyl field}.
In Ref.~\cite{Compere:2018ylh}, the authors also postulated the existence of the superrotation field, which was argued to be implicitly contained in $\mathring q_{AB}$.
If it happens that $\mcB$ is related to $\Upsilon^A$, one may call $\mcB$ the superboost field.
In the case of the Weyl BMS symmetry group, $\Upsilon^A$ plays the similar role as the superrotation transformation, and it is also implicitly contained in $\mathring q_{AB}$.
It is also possible to start with a more complicated spacetime, such as the Schwarzschild or the Kerr spacetime \cite{Schwarzschild:1916uq,Kerr:1963ud}, and also obtain different vacuum states \cite{Hou:2024odb,Hou:2026mtu}.
These distinct vacuum configurations differ from each other not only by $\mcC$ and $\mcB$, but also by $\mathring M$ and $\mathring N_A$.
In the current work, we will analyze the asymptotic behavior of the C-metric, and determine the vacuum configuration.
It turns out that its vacuum configurations at both $u\to\pm\infty$ can be described by shear and news given by Eqs.~\eqref{eq-vsh} and \eqref{eq-vnews}, respectively, where $\mcC$ and $\mcB$ take different values at $u\to\pm\infty$.
These vacuum configurations differ from the previously investigated ones, particularly, in that their 2-metric $\mathring q_{AB}$ is still the unit round metric, and $\mathring\scR=2$.

\section{The C-metric}
\label{sec-cmet}

\subsection{The basic properties}
\label{sec-cmet-pro}

The C-metric takes different forms in literature.
Here, we will use the following one \cite{Hong:2003gx,Griffiths:2006tk,Sladek:2010wy},
\begin{equation}
    \ud\tilde s^2=\frac{1}{\alpha^2(x+y)^2}\left(-F\ud\tau^2+\frac{\ud y^2}{F}+\frac{\ud x^2}{G}+G\kappa^2\ud\varphi^2\right),
\end{equation}
where $0<\varphi<2\pi$, $G(x)=(1-x^2)(1+2\alpha mx)$, and $F(y)=-G(-y)$.
$\alpha$, $m$ and $\kappa$ are constants.
As one can see, this spacetime has the axial symmetry with the Killing vector $(\pd_\phi)^a$.
$\kappa$ is the conicity parameter. If $0<2\alpha m<1$,
there are three roots of $G(x)=0$, which are
\begin{equation}
    \label{eq-g-roots}
    x_1=-1/2\alpha m,\quad x_2=-1,\quad x_3=1.
\end{equation}
Although C-metric describes 4 different spacetimes \cite{Griffiths:2006tk,Sladek:2010wy}, depending on the ranges of $x$ and $y$, we will focus on the one with $x_2<x<x_3$ and $x+y>0$.
Then, set $x=\cos\vartheta$, $y=1/\alpha r$ and $\tau=\alpha t$.
The metric becomes
\begin{equation}
    \label{eq-cmet-sph}
    \begin{split}
        \ud\tilde s^2=  \frac{1}{(1+\alpha r\cos\vartheta)^2} & \left[-Q\ud t^2+\frac{\ud r^2}{Q}\right.                                                       + \\
                                                              & \left.r^2\left(\frac{\ud \vartheta^2}{P}+P\kappa^2\sin^2\vartheta\ud \varphi^2\right)\right],
    \end{split}
\end{equation}
where $P(\vartheta)=1+2\alpha m\cos\vartheta$ and $Q(r)=(1-\alpha^2r^2)(1-2m/r)$.
Due to $\kappa$, the physical angle $\Delta\tilde\varphi$ is not $2\pi$ if one goes around a small circle centered at a point on the axis of symmetry.
This angle can be computed as the ratio between the circumference of the circle and the radius at the large $r$,
\begin{equation}
    \label{eq-angle}
    \begin{split}
        \Delta\tilde\varphi= & \lim_{r\rightarrow\infty}\frac{2\pi r\sqrt{P}\kappa\delta\vartheta/(1+\alpha r\cos\vartheta)}{r\delta\vartheta/\sqrt{P}} \\
        =                    & \left\{
        \begin{array}{ll}
            2\pi\kappa (1+2\alpha m), & \vartheta\sim0,   \\
            2\pi\kappa(1-2\alpha m),  & \vartheta\sim\pi.
        \end{array}
        \right.
    \end{split}
\end{equation}
If $\Delta\tilde\varphi=2\pi$ near $\vartheta=0$, $\kappa=1/(1+2\alpha m)$, and the cosmic string is along $\vartheta=\pi$ axis.
Then, the C-metric describes a pair of uniformly accelerated Schwarzschild black holes, dragged by two cosmic strings.
If $\Delta\tilde\varphi=2\pi$ near $\vartheta=\pi$, $\kappa=1/(1-2\alpha m)$.
The two black holes are supported by strut.
In this work, we consider the case where
\begin{equation}
    \kappa=\frac{1}{1-2\alpha m},
\end{equation}
so that the two black holes are accelerated due to the support of the strut.

There are two types of horizons.
Set $Q(r)=0$, and one finds two solutions,
\begin{equation}
    \label{eq-rhs}
    r_a=\frac{1}{\alpha},\quad r_e=2m.
\end{equation}
The horizon at $r_e=2m$ is the black hole event horizon, and $m$ can be interpreted as the mass of the black holes.
The horizon at $r_a=1/\alpha$ is an acceleration horizon.
$\alpha$ can be roughly treated as the 4-acceleration of the black holes.
Although these black holes are accelerated, these two horizons are nevertheless Killing horizons \cite{Griffiths:2006tk}.

The hypersurface with $x+y=0$ is the boundary of the spacetime.
Actually, it is the null infinity.
We will focus on this boundary.
So in the next subsection, we will review the method to get the suitable conformal factor briefly \cite{Sladek:2010wy}.

\subsection{The conformal transformation}
\label{sec-cmet-cf1}

Although the physical interpretation of the C-metric is quite complex, it is actually an asymptotically flat metric.
This can be seen by performing a suitable conformal transformation, determining the conformal factor $\Omega$, and examining whether $\Omega$ satisfies the requirements discussed in Sec.~\ref{sec-cc-intro}.

Following Ref.~\cite{Sladek:2010wy}, one starts with a coordinate transformation,
\begin{equation}
    \label{eq-1st-cotr}
    w=\tau+\int\frac{\ud y}{F(y)},\quad
    \rho=\alpha(x+y),
\end{equation}
to rewrite the physical metric in the following form,
\begin{equation}
    \label{eq-cmet-1c}
    \begin{split}
        \ud\tilde s^2=  \frac{1}{\rho^2} & \left[-(F+G)\ud w^2+\frac{2}{\alpha}\ud w\ud\rho\right.                         \\
                                         & \left.\quad+G\left(\ud w-\frac{\ud x}{G}\right)^2+G\kappa^2\ud\varphi^2\right].
    \end{split}
\end{equation}
The null infinity is now at $\rho=0$.
Then, one tries the conformal factor $\Omega'=\rho\Omega_S$, and the conformal metric $\ud s'^2=\rho^2\Omega_S^2\ud\tilde s^2$ is required to have the following restriction to the null infinity $\rho=0$,
\begin{equation}
    \label{eq-cmet-cf1-res}
    \begin{split}
        \ud s'^2|_{\scri}= & \Omega_S^2G\left(\ud w-\frac{\ud x}{G}\right)^2+\Omega_S^2G\kappa^2\ud\varphi^2 \\
        \equiv             & \ud\Theta^2+\sin^2\Theta\ud\Phi^2.
    \end{split}
\end{equation}
One naturally identifies $\varphi=\Phi$, and then, determines
\begin{equation}
    \label{eq-def-os}
    \Omega_S=\frac{\sin\Theta}{\kappa\sqrt G}.
\end{equation}
Now, the conformal metric is
\begin{equation}
    \label{eq-cmet-cf1}
    \mathrm{d}s'^2=\Omega_S^2\left[ -(F+G)\mathrm{d}w+\frac{2}{\alpha}\mathrm{d}\rho \right]\mathrm{d}w+\mathrm{d}\Theta^2+\sin^2\Theta\mathrm{d}\Phi^2.
\end{equation}
Given
\begin{equation}
    \label{eq-domp}
    \ud\Omega'=\Omega_S\left( \mathrm{d}\rho-\frac{\rho}{2}G'\mathrm{d}w+\rho\frac{\cos\Theta+\kappa G'/ 2}{\sin\Theta}\mathrm{d}\Theta \right),
\end{equation}
with $G'=\ud G/\ud x$, it seems that $\ud s'^2$ is the suitable conformal metric.
However, one can check that the Bondi gauge condition~\eqref{eq-ect-bg} does not hold.
As a matter of fact,
\begin{equation}
    \nabla'_w\nabla_\rho\Omega'=\pd_w\Omega_S,\quad\nabla'_\rho\nabla'_\Theta\Omega'=\pd_\Theta\Omega_S,
\end{equation}
where $\nabla'_a$ is the covariant derivative of $\ud s'^2$.
Although neither of these expressions is written in the conformal Bondi-Sachs coordinates, they are tensorial equations.
They are nonvanishing in any coordinate system, evaluated on $\scri$.

To get the correct conformal factor, one would have to use the method proposed in Ref.~\cite{Tafel:2000bsp}.
The residual conformal transformation starts to play a role,
\begin{equation}
    \label{eq-res-cf}
    \Omega=\omega\Omega'.
\end{equation}
Since the transformation with $\Omega'$ already puts the angular part of $\ud s'^2$ to the desired form, one can try $\omega=1+\Omega'\varpi$.
Then, demand
\begin{equation}
    \label{eq-cds}
    \Omega^{-2}g^{ab}\nabla_a\Omega\nabla_b\Omega\hat=1,\quad \Omega^{-1}g^{ab}\nabla_a\nabla_b\Omega\hat=2.
\end{equation}
The conformal transformation rule of the covariant derivative, together with the above relations, implies that
\begin{equation}
    \label{eq-varpi}
    \varpi=\frac{\Gj(x)}{2\alpha\kappa}\sin\Theta(1-\cot^2\Theta)+\frac{\kappa G'}{4\alpha\sin\Theta\sqrt G}+\frac{\cot\Theta}{\alpha\sqrt G},
\end{equation}
where
\begin{equation}
    \label{eq-def-gj}
    \Gj(x)\equiv\int^x\frac{\ud x'}{G(x')^{3/2}}.
\end{equation}
The new conformal factor $\Omega=(1+\rho\Omega_S\varpi)\rho\Omega_S$, which could also be put in the following form,
\begin{equation}
    \label{eq-f-omega}
    \Omega=\frac{\rho\Omega_S}{1-\rho\Omega_S\varpi},
\end{equation}
is the desired conformal factor.
It satisfies the Bondi gauge condition~\eqref{eq-ect-bg}.

Therefore, the unphysical metric now takes the following form,
\begin{equation}
    \label{eq-cmet-cff}
    \begin{split}
        \ud s^2=  \frac{1}{(1-\rho\Omega_S\varpi)^2} & \bigg\{\Omega_S^2\left[ -(F+G)\mathrm{d}w+\frac{2}{\alpha}\mathrm{d}\rho \right]\mathrm{d}w \\
                                                     & \quad +\mathrm{d}\Theta^2+\sin^2\Theta\mathrm{d}\Phi^2\bigg\},
    \end{split}
\end{equation}
which is not in the conformal Bondi-Sachs coordinates.
The retarded time $u$ can be obtained by evaluating
\begin{equation}
    \label{eq-def-u}
    g^{ab}\nabla_b\Omega\nabla_bu\hat=1,
\end{equation}
which gives
\begin{equation}
    \label{eq-def-u-1}
    u=\frac{\sin\Theta}{\alpha\kappa}\Gj(x)+\order{\rho}.
\end{equation}
Even with this $u$, one can check $(u,\Omega,\Theta,\Phi)$ is not the correct conformal Bondi-Sachs coordinates.
This is because the method proposed in Ref.~\cite{Tafel:2000bsp} relies mainly on quantities evaluated on $\scri$.
The real conformal Bondi-Sachs coordinates differ by quantities of order $\rho$.
So one assumes the further coordinate transformation
\begin{subequations}
    \label{eq-fur-ct}
    \begin{gather}
        u=\frac{\sin\Theta}{\alpha\kappa}\Gj(x)+\rho U,\\
        \Omega=\frac{\rho\Omega_S}{1-\rho\Omega_S\varpi},\\
        \theta=\Theta+\rho \Psi,\\
        \phi=\Phi.
    \end{gather}
\end{subequations}
where $U$ and $\Psi$ are functions of $w,\rho$, and $\Theta$.
We set $\phi=\Phi$ to respect the axial symmetry.
Then, the conditions
\begin{equation}
    \label{eq-bs-cds}
    g^{ab}\nabla_au\nabla_bu=g^{ab}\nabla_au\nabla\theta=0,
\end{equation}
can be used to determine $U$ and $\Psi$.
In reality, one would just have to series expand $U$ and $\Psi$ in powers of $\rho$ and determine their expansion coefficients.
The useful coefficients are
\begin{gather}
    U|_{\rho=0}=-\frac{(\kappa-\sqrt G\Gj\cos\Theta)^2}{2\alpha^2\kappa^3G^{3/2}}\sin\Theta,\\
    \Psi|_{\rho=0}=\frac{\kappa-\sqrt G\Gj\cos\Theta}{\alpha\kappa^2G}\sin\Theta.
\end{gather}
None of the remaining coefficients is needed.
Then, the conformal Bondi-Sachs coordinates are $u,\Omega,\theta,\phi$.
It is very difficult to express the conformal metric directly in this coordinate system.
In particular, the presence of the function $\Gj(x)$ makes the actual coordinate transformation impossible, although $\Gj(x)$ can be written in terms of special functions \cite{Sladek:2010wy}.

In the following, we will obtain several important quantities characterizing the asymptotic properties of the C-metric, based on Eq.~\eqref{eq-cmet-cff} in the coordinates $x^\tmu=(w,\rho,\Theta,\Phi)$.
Although the coordinate transformation~\eqref{eq-fur-ct} will not be directly used, its Jacobian matrix is needed.
This is because the desired tensors, e.g., $c_{ab}$, will be initially computed in the coordinates $\{x^\tmu\}$ with components $c_{\tmu\tnu}$.
Define the Jacobian as
\begin{equation}
    \label{eq-def-jac}
    J_\tmu{}^{\nu}=\frac{\pd x^\nu}{\pd x^\tmu},
\end{equation}
where $x^\nu=(u,\Omega,\theta,\phi)$.
Its inverse is $J^{\tmu}{}_\nu$.
Then, $c_{\mu\nu}=J^\trho{}_\mu J^\tsigma{}_\nu c_{\trho\tsigma}$ gives the components in the conformal Bondi-Sachs coordinates.
Note that the explicit expressions of these components are written in the coordinates $\{x^\tmu\}$, as we will not take the inverse transformation of Eq.~\eqref{eq-fur-ct}.
The expression of $J_\tmu{}^{\nu}$ is complicated, and is not provided here.

\section{The asymptotic properties of the C-metric}
\label{sec-cmet-asym}

Now, the suitable conformal factor has been determined for the C-metric.
One would like to study the asymptotic properties of the C-metric.
Basically, one has to obtain the shear tensor $c_{AB}$, the news tensor $N_{AB}$, the Bondi mass aspect $M$ and the angular momentum aspect $N_A$.
Moreover, one can also calculate the scalar curvature $\scR$ of the induced metric $q_{AB}$.
These are the quantities appearing in Eqs.~\eqref{eq-cmfs} and \eqref{eq-evos}.

The induced metric $q_{AB}$ is just the unit round metric.
So $\scR=2$, which can be easily checked.
The first expression in Eq.~\eqref{eq-cds} means that
\begin{equation}
    \label{eq-cm-scr}
    \scR=2,
\end{equation}
taking into account Eqs.~\eqref{eq-goo-xi} and \eqref{eq-goo-xis}.
This is consistent with the restriction of Eq.~\eqref{eq-cmet-cff} to $\scri$ which is just the unit round metric.

To determine the shear tensor $c_{AB}$, we need the covector $l_\tmu=\nabla_\tmu u$.
Here, the indices are $\tmu$, meaning that this quantities is computed in the coordinates $\{x^\tmu\}$.
Compute its covariant derivative $\nabla_\tmu l_\tnu$, and take the projection,
\begin{equation}
    \label{eq-cal-sig}
    \Sigma_{\tmu\tnu}=\Pi^{\trho}{}_{\tmu}\Pi^{\tsigma}{}_{\tnu}\nabla_{\trho}l_{\tsigma}.
\end{equation}
Here, the projector $\Pi^{\trho}{}_{\tmu}$ is given by Eq.~\eqref{eq-def-proj} with $n_\tmu=\nabla_\tmu\Omega$.
Unlike the counterparts in Sec.~\ref{sec-cc-intro}, $l_\tmu$, $n_\tmu$, and $\Pi^\tmu{}_\tnu$ shall be viewed as tensors defined in the bulk, not just on $\scri$.
So the computation of the right-hand side can be done with the metric \eqref{eq-cmet-cff} in the bulk, and then take the limit $\rho\to0$.
It turns out that at the $\order{\rho^0}$, only the angular components of $\Sigma_{\tmu\tnu}$ are nonzero, and $\Sigma_{\tmu\tnu}$ is actually traceless.
The shear tensor in the conformal Bondi-Sachs coordinates shall be given by
\begin{equation}
    \label{eq-sh-sig}
    c_{\mu\nu}\hat=2J^\trho{}_\mu J^\tsigma{}_\nu \Sigma_{\trho\tsigma},
\end{equation}
and the nonvanishing components are
\begin{equation}
    \label{eq-cmet-st}
    \begin{split}
        c_{\theta\theta}= & \frac{\csc\theta}{\alpha\kappa} \left( \Gj+\frac{\kappa^2G'}{2\sqrt G} \right), \\
        c_{\phi\phi}=     & -c_{\theta\theta}\sin^2\theta.
    \end{split}
\end{equation}
Obviously, $c_{AB}$ is symmetric and traceless, as expected.

Now, one can move on to obtain the news tensor based on Eqs.~\eqref{eq-def-news} and \eqref{eq-c-news}.
One simply calculates
\begin{equation}
    \label{eq-def-cs1}
    \bar\cS_{\tmu\tnu}\equiv-2\Omega^{-1}\Pi^\trho{}_\tmu\Pi^\tsigma{}_\tnu\nabla_\trho n_\tsigma,
\end{equation}
and evaluates the result at $\rho=0$.
Unlike what happened previously, $\bar\cS_{\tmu\tnu}|_{\scri}$ has nonvanishing $\bar\cS_{\rho\rho}$ and $\bar\cS_{\rho\Theta}$.
This means that in order to extract $N_{AB}$, one has to make use of the Jacobian matrix of the coordinate transformation \eqref{eq-fur-ct}.
The contracted tensor $J^\trho{}_\mu J^\tsigma{}_\nu\bar\cS_{\trho\tsigma}$ has vanishing components if any of the indices $\mu,\nu$ take the value of $u$ or $\Omega$.
This tensor is automatically traceless, as a consequence of the second condition in Eq.~\eqref{eq-cds}.
Therefore, the news tensor is
\begin{equation}
    \label{eq-news-cs}
    N_{\mu\nu}\hat=J^\trho{}_\mu J^\tsigma{}_\nu\bar\cS_{\trho\tsigma},
\end{equation}
and has the following nonvanishing components
\begin{equation}
    \label{eq-cmet-news}
    \begin{split}
        N_{\theta\theta}= & \frac{1}{\sin^2\theta}\left( 1-\frac{\kappa^2}{4}G'^2+\frac{\kappa^2}{2}GG'' \right), \\
        N_{\phi\phi}=     & -N_{\theta\theta}\sin^2\theta.
    \end{split}
\end{equation}
The results \eqref{eq-cmet-st} and \eqref{eq-cmet-news} shall be consistent, i.e., Eq.~\eqref{eq-n-sig} shall hold.
Since on $\scri$,
\begin{equation}
    \lie_n=\pd_u=\frac{\alpha\kappa\sqrt G}{\sin\Theta}\pd_w,
\end{equation}
one can check that $\pd_uc_{\theta\theta}=-N_{\theta\theta}$.

Now, it is ready to obtain the Bondi mass aspect $M$.
By Eq.~\eqref{eq-repsi2},
\begin{equation}
    \label{eq-calc-bm}
    M=-\frac{1}{2}\lim_{\Omega\to0}\Omega^{-1}\cC_{u\Omega u\Omega}+\frac{1}{8}N^{AB}c_{AB}.
\end{equation}
Here, $\cC_{u\Omega u\Omega}$ is the component of the Weyl tensor in the conformal Bondi-Sachs coordinates.
With Eq.~\eqref{eq-cmet-cff}, one can compute the Weyl tensor $\cC_{\tmu\tnu\trho\tsigma}$, divide it by $\Omega$, and take the limit $\rho\to0$.
After that, one performs the coordinate transformation using the Jacobian matrix $J^\tmu{}_\nu$, that is, $\lim_{\Omega\to0}\Omega^{-1}C_{u\Omega u\Omega}=\lim_{\rho\to0}\Omega^{-1}C_{\tmu\tnu\trho\tsigma}\jac^\tmu{}_{u}\jac^\tnu{}_{\Omega}\jac^\trho_u\jac^\tsigma_\Omega$.
Substituting the result into Eq.~\eqref{eq-calc-bm}, one gets
\begin{equation}
    \label{eq-cmet-mb}
    \begin{split}
        M= & \frac{\kappa\csc^3\theta}{8\alpha\sqrt G} \left( \frac{\kappa^2}{4}G'^3-G'-\frac{\kappa^2}{2}GG'G''+\frac{\kappa^2}{3}G^2G^{[3]} \right) \\
           & -\frac{\csc^3\theta}{4\alpha\kappa}\Gj \left( 1+\frac{\kappa^2}{2}GG''-\frac{\kappa^2}{4}G'^2 \right)                                    \\
           & -\frac{\kappa\csc\theta\cot^2\theta}{8\alpha}G^{5/2}G^{[3]},
    \end{split}
\end{equation}
where $G^{[3]}=\ud^3G/\ud x^3$.
Up to now, we have determined $c_{AB}$, $N_{AB}$ and $M$.
They all agree with the results of Ref.~\cite{Sladek:2010wy} (with their $\alpha=0$).

The Bondi angular momentum aspect $N_A$ was not given in Ref.~\cite{Sladek:2010wy}.
In the current work, $N_A$ can be obtained with Eq.~\eqref{eq-calc-na}, i.e.,
\begin{equation}
    \label{eq-calc-na-1}
    \begin{split}
        N_A= & \lim_{\Omega\to0}\Omega^{-1}\cC_{u\Omega\Omega A}                                                        \\
        =    & \delta^\theta_A\frac{\cot^3\theta}{8\alpha^2}G^{3/2}G^{[3]}\Gj \left(G\Gj^2-\kappa^2\sec^2\theta\right).
    \end{split}
\end{equation}
This quantities was calculated following the similar procedure to compute $\lim_{\Omega\to0}\Omega^{-1}C_{u\Omega u\Omega}$.
The $\phi$-component is zero.
This is consistent with the axial symmetry of the spacetime, with $(\pd_\phi)^a$ the Killing vector field.

From Eq.~\eqref{eq-cmet-st}, the shear tensor is singular at $\theta=0$.
The similar singular behavior also shows up in Eqs.~\eqref{eq-cmet-news}, \eqref{eq-cmet-mb}, and \eqref{eq-calc-na-1}.
This is due to the conic singularity of the C-metric.
In fact, the C-metric is one example of a locally asymptotically flat spacetime \cite{Ashtekar:1981ar}.
This does not forbid us from using the conformal completion formalism, as this formalism is mostly formulated in local terms.
Now, one can analyze the memory effect in the next section.

\section{Gravitational memory effects}
\label{sec-mm}

The memory effect is closely related to the total changes in $c_{AB}$ and $N_{AB}$ between $u=-\infty$ and $u=+\infty$.
If the total changes are nonvanishing, then the memory effects exist.
Thus, it is necessary to analyze their behaviors at $u\to\pm\infty$.
As shown below, they indeed take different forms at $u\to\pm\infty$.
In particular, their forms at $u\to\pm\infty$ indicate that the C-metric starts with a vacuum state and ends with a second one.
So the vacuum transition occurs.
This transition is not only characterized by the change in the supertranslation field, but also by the variation in the superboost field.
This leads to different types of the memory effects.

\subsection{Vacuum transition}
\label{sec-vact}

According to the previous analysis, the shear tensor is given by Eq.~\eqref{eq-cmet-st}.
Its limiting behavior can be investigated.
For this end, one has to work out the explicit relation between $u$ and $x$ when $u\to\pm\infty$.
This requires to study the property of the function $\Gj(x)$.
As discussed in Appendix D of Ref.~\cite{Sladek:2010wy}, $\Gj(x)$ can be expressed in terms of the incomplete elliptic integrals of the first and the second kind, EllipticF and EllipticE, respectively.
Given the asymptotic behaviors of the incomplete elliptic integrals, one can work out the approximate forms of $\Gj(x)$ when $x\to x_2=-1$ and $x\to x_3=1$, and substitute them into Eq.~\eqref{eq-def-u-1} to get
\begin{widetext}
    \begin{equation}
        \label{eq-u-lim}
        u\hat=\frac{\sin\Theta}{\alpha\kappa}\left\{
        \begin{array}{cc}
            \displaystyle-\frac{2}{(ad_{21}d_{32})^{3/2}\sqrt\xi_2}+C_2-\frac{3(d_{32}-d_{21})}{a^{3/2}(d_{21}d_{32})^{5/2}}\sqrt\xi_2+\order{\xi_2^{3/2}},      & x\to x_2, \\
            \displaystyle\frac{2}{(ad_{32}d_{31})^{3/2}\sqrt\zeta_3}+C_3+\frac{3(d_{32}+d_{31})}{a^{3/2}(d_{32}d_{31})^{5/2}}\sqrt\zeta_3+\order{\zeta_3^{3/2}}, & x\to x_3.
        \end{array}
        \right.
    \end{equation}
    Here, in order to make expressions more compact, we defined $a=2m\alpha$, $d_{ij}=x_i-x_j$, $\xi_2=x-x_2$, and $\zeta_3=x_3-x$.
    $C_2$ and $C_3$ are integration constants, referring to Eq.~\eqref{eq-def-gj}.
    Also note that we evaluated Eq.~\eqref{eq-def-u-1} on the null infinity, which is sufficient for discussing the memory effect.
    To fix $C_2$ and $C_3$, one requires $u|_{x=(x_2+x_3)/2}\hat=0$, then, $C_i=\mathcal F(i)$ ($i=2,3$) with
    \begin{equation}
        \label{eq-def-calf}
        \begin{split}
            \mathcal F(i)= & \frac{4m\alpha(1+4m^2\alpha^2)}{(1-4m^2\alpha^2)^2}+
            (-1)^i \frac{1+12m^2\alpha^2}{(1-4m^2\alpha^2)^2}\sqrt{1-(-1)^i2m\alpha}\text{EllipticE}\left(\frac{\pi}{4}, \frac{(-1)^{i+1}4m\alpha}{1-(-1)^{i}2m\alpha} \right) \\
                           & -\frac{1}{(1-4m^2\alpha^2)\sqrt{1-(-1)^i2m\alpha}}\text{EllipticF}\left( \frac{\pi}{4}, \frac{(-1)^{i+1}4m\alpha}{1-(-1)^{i}2m\alpha} \right).
        \end{split}
    \end{equation}
    To get these results, one has to use the exact expression for $\Gj(x)$.
    From Eq.~\eqref{eq-u-lim}, one finds out that when $x\to x_2$, $u\to-\infty$, and when $x\to x_3$, $u\to+\infty$.

    Now, one can work out the limiting behaviors of the shear tensor,
    \begin{equation}
        \label{eq-cmet-st-lim}
        c_{\theta\theta}=\left\{
        \begin{array}{cc}
            \displaystyle\frac{1}{\sin^2\theta}\left[ \frac{(\kappa ad_{21}d_{32})^2}{4}-1 \right]u-\frac{\kappa(ad_{21}d_{32})^2}{4\alpha} \frac{C_2}{\sin\theta}+\order{\frac{1}{u}}, & u\to -\infty, \\
            \displaystyle\frac{1}{\sin^2\theta}\left[ \frac{(\kappa ad_{31}d_{32})^2}{4} -1\right]u-\frac{\kappa(ad_{31}d_{32})^2}{4\alpha} \frac{C_3}{\sin\theta}+\order{\frac{1}{u}}, & u\to +\infty.
        \end{array}
        \right.
    \end{equation}
    Once the explicit expressions for $x_i$, i.e. Eq.~\eqref{eq-g-roots}, are put into the above equation, one has
    \begin{equation}
        \label{eq-cm-st-ev}
        c_{\theta\theta}=\left\{
        \begin{array}{cc}
            \displaystyle-\frac{1-2m\alpha}{\alpha} \frac{C_2}{\sin\theta}+\order{\frac{1}{u}},                                                                       & u\to -\infty, \\
            \displaystyle\frac{8m\alpha}{(1-2m\alpha)^2} \frac{u}{\sin^2\theta}-\frac{(1+2m\alpha)^2}{\alpha(1-2m\alpha)} \frac{C_3}{\sin\theta}+\order{\frac{1}{u}}, & u\to +\infty.
        \end{array}
        \right.
    \end{equation}
    As one can see, as $u\to-\infty$, $c_{\theta\theta}$ approaches a constant, while when $u\to+\infty$, $c_{\theta\theta}$ becomes a linear function of $u$.
    The asymptotic behavior of the news tensor can also be obtained, given by
    \begin{equation}
        \label{eq-news-lim}
        N_{\theta\theta}=\left\{
        \begin{array}{cc}
            \displaystyle\order{\frac{1}{u^2}},                                                        & u\to-\infty, \\
            \displaystyle\frac{-8m\alpha}{(1-2m\alpha)^2}\frac{1}{\sin^2\theta}+\order{\frac{1}{u^2}}, & u\to+\infty.
        \end{array}
        \right.
    \end{equation}
    Therefore, the final news tensor is nonzero.
    The forms of $c_{\theta\theta}$ at $u\to\pm\infty$ suggest that the C-metric might be in the some vacuum states then.

    It turns out that the news tensor at $u\to+\infty$ can be expressed in terms of a scalar function $e^{-\mcB^+}$, given by,
    \begin{equation}
        \label{eq-sbf}
        e^{-\mcB^+}=k\frac{\sin\theta'}{\sin\theta}=(2\kappa-1)\frac{\sin\theta'}{\sin\theta},\quad k\equiv\frac{1+2m\alpha}{1-2m\alpha},
    \end{equation}
    where $\theta'=\theta'(\theta)$ is an intermediate function such that $\ud\theta'/\ud\theta=e^{-\mcB^+}$.
    It is easy to find that $\tan\frac{\theta'}{2}=A \tan^k\frac{\theta}{2}$ with $A$ a positive integration constant.
    Near $\theta=0$, $\theta'/2\propto (\theta/2)^k$, and $\sin\theta'/\sin\theta\sim\theta'/\theta\propto (\theta/2)^{k-1}$.
    Since $k>1$, $\lim_{\theta\to0}e^{-\mcB^+}=0$.
    Near $\theta=\pi$, define $\theta=\pi-\epsilon$ and $\theta'=\pi-\epsilon'$, so $\tan\frac{\epsilon'}{2}\propto\tan^k\frac{\epsilon}{2}$, and $e^{-\mcB^+}\propto \sin\epsilon'/\sin\epsilon$.
    The similar argument means that $\lim_{\theta\to\pi}e^{-\mcB^+}=0$.
    Therefore, $e^{-\mcB^+}$ is a smooth function on the 2-sphere $\mathbb S^2$, and $\mcB^+$ is singular at $\theta=0,\pi$.
    One can show that
    \begin{equation}
        \label{eq-news-lim-neg}
        N^+_{AB}\equiv\lim_{u\to-\infty}N_{AB}=-2e^{-\mcB^+}\sD_{\langle A}\sD_{B\rangle}e^{\mcB^+}.
    \end{equation}
    It can be shown that $2(e^{-2\mcB^+}-\sD^2\mcB^+)=2$, which is consistent with Eq.~\eqref{eq-cm-scr}.
    At $u\to-\infty$, the rescaling field can be taken to be zero, i.e., $\mcB^-=0$.
    Therefore, $N_{AB}$ satisfies Eq.~\eqref{eq-def-vac-bs} at $u\to\pm\infty$.
    The shear tensor $c_{AB}$ at $u\to\pm\infty$ can be rewritten in terms of two additional supertranslation fields $\mcC^{\pm}$,
    \begin{equation}
        \label{eq-stf}
        \mcC^-=\frac{1-2m\alpha}{\alpha}C_2\sin\theta,\;\; \mcC^+=\frac{1-2m\alpha}{\alpha}C_3\sin\theta,
    \end{equation}
    such that \cite{Hou:2026mtu}
    \begin{subequations}
        \label{eq-st-lims}
        \begin{gather}
            \lim_{u\to-\infty}c_{AB}=2\sD_{\langle A}\sD_{B\rangle}\mcC^-,\\
            \lim_{u\to+\infty}c_{AB}=2\sD_{\langle A}\sD_{B\rangle}\mcC^+-(u-\mcC^+)N^+_{AB}.
        \end{gather}
    \end{subequations}
    One may perform a Weyl rescaling transformation parameterized by $\mcW$ to remove the term linear in $u$ from $\lim_{u\to+\infty}c_{AB}$.
    By Eq.~\eqref{eq-trs-sh}, the transformed $c_{AB}$ near $u\to+\infty$ takes the following form,
    \begin{equation}
        \label{eq-trs-sh-w}
        \lim_{\tdu\to+\infty}\tilde c_{AB}=e^\mcW\lim_{u\to+\infty}c_{AB}+2u\sD_{\langle A}\sD_{B\rangle}e^\mcW,
    \end{equation}
    where the conformal properties of $\sD_A$ have been used \cite{Wald:1984rg}.
    One can show that, as long as,
    \begin{equation}
        \label{eq-w-val}
        e^{-\mcW}=\tilde k\frac{\sin\theta''}{\sin\theta}=\frac{\ud\theta''}{\ud\theta},\quad \tilde k\equiv\sqrt{1-\frac{8m\alpha}{(1-2m\alpha)^2}},
    \end{equation}
    $\tilde c_{AB}$ is independent of $\tdu=e^\mcW u$ near $\tdu\to+\infty$.
    By Eq.~\eqref{eq-idxq}, the transformed  $\tilde q_{AB}$ no longer takes the form of the round metric, but since $\tilde\scR=2(e^{-2\mcW}-\sD^2\mcW)=2$ due to Eq.~\eqref{eq-fwbms-scr}, $\tilde q_{AB}$ is actually the round metric, not in the standard form.
    One may change it to the standard form by performing a suitable $\mathbb S^2$-diffeomorphism $\Upsilon^A$, such that the new angular coordinates are $\bar\theta=\Upsilon^\theta(\theta)+\order{\Omega}$ and $\bar\phi=\phi$.
    $\Upsilon^\theta$ shall satisfy
    \begin{equation}
        \frac{\ud\Upsilon^\theta}{\ud\theta}=\frac{1}{\tilde k}\frac{\sin\theta}{\sin\theta''}=\frac{\sin\Upsilon^\theta}{\sin\theta}.
    \end{equation}
    Since $\mcB^+$ is removed by $\mcW$, followed by $\Upsilon^A$, $\mcB^+$ may be called the superboost field.

    Apparently, both expressions in Eq.~\eqref{eq-st-lims} take the forms of the vacuum configuration.
    Thus, the C-metric actually describes a dynamical process, starting from and ending with two vacuum states.
    The initial vacuum state is characterized by $\mcC^-$ and $\mcB^-(=0)$, and the final vacuum state is determined by $\mcC^+$ and $\mcB^+$.
    Therefore, the C-metric describes a process involving two types of vacuum transition simultaneously, the supertranslation transition ($\mcC^-\to\mcC^+$) and the superboost transition ($\mcB^-\to\mcB^+$).
    Very interestingly, the 2-metric $q_{AB}$ does not change at all, $\pd_uq_{AB}=0$, even though the superboost transition occurs.
    This is really different from the vacuum transition considered in Ref.~\cite{Compere:2018ylh}.

    Before discussing the memory effects, one could also evaluate the limiting behaviors of $M$ and $N_A$ at $u\to\pm\infty$.
    It turns out that
    \begin{equation}
        \lim_{u\to\pm\infty}N_A=\order{\frac{1}{u^2}},
    \end{equation}
    so it can be ignored.
    The limiting behavior of the mass aspect  is given by
    \begin{equation}
        \label{eq-mb-lim}
        M=\left\{
        \begin{array}{cc}
            \displaystyle  \order{\frac{1}{u^2}},                                                                                                                         & u\to-\infty, \\
            \displaystyle-\frac{16m^2\alpha^2}{(1-2m\alpha)^4}\frac{u}{\sin^4\theta}+\frac{2m(1+2m\alpha)^2}{(1-2m\alpha)^3}\frac{C_3}{\sin^3\theta}+\order{\frac{1}{u}}, & u\to+\infty.
        \end{array}
        \right.
    \end{equation}
    One can show that the covariant mass aspect $\mcM$ \cite{Freidel:2021fxf} is trivial at $u\to\pm\infty$,
    \begin{equation}
        \label{eq-cvms}
        \mcM=\order{\frac{1}{u}}.
    \end{equation}
    Thus, at $u\to\pm\infty$, the C-metric is not only in the vacuum state, but more specifically, in the flat vacuum state \cite{Freidel:2021fxf}.

    The initial and final vacua are different not only in the supertranslation and superboost fields, but also in their conserved charges.
    If one wants to computes the conserved charges associated with the generators in the extended/generalized BMS algebra, one may make use of Eq.~(5.49) in Ref.~\cite{Compere:2018ylh}.
    In that work, a suitable renormalization scheme was implemented in order to cope with the linear dependence of $c_{AB}$ on $u$ at $u\to\pm\infty$.
    One can check that all of these charges vanish.
    One shall compute the charges associated with the generators in the Weyl BMS algebra.
    Although Ref.~\cite{Freidel:2021fxf} provides the formulae, they are divergent.
    One would have to renormalize them to obtain the finite values, following procedures in Ref.~\cite{Chandrasekaran:2021vyu}, for instance.
    This will be done in the future.

\end{widetext}

\subsection{Gravitational memory effects}
\label{sec-cmet-mmef}

Now, let us consider the motion of test particles near the null infinity.
It can be shown that the 4-velocity of the test particle is roughly given by $n^a\hat=(\pd_u)^a$ \cite{Strominger:2014pwa,Hou:2021bxz}.
This shall be compared with the 4-velocity used in Sec.~(4.5) in Ref.~\cite{Compere:2018ylh}, which is $\sim\sqrt{2/\scR}(\pd_u)^a$.
Since $\scR=2$ by Eq.~\eqref{eq-cm-scr}, these two velocities coincide with each other.
If the spatial deviation vector between two neighboring test particles is $S^a$, then the (physical) geodesic deviation equation $n^c\tilde\nabla_c(n^b\tilde\nabla_b S^a)=-\tilde R_{cbd}{}^an^cS^bn^d$ \cite{Wald:1984rg} can be rewritten as \cite{Hou:2021bxz}
\begin{equation}
    \label{eq-gdev}
    \ddot S_a=\frac{\Omega}{4}K_{ab}S^b+\order{\Omega^2}.
\end{equation}
Note that $S^a$ represents the physical separation.
With Eq.~\eqref{eq-ssk}, one gets $K_{ab}=2\lie_nN_{ab}=2\dot N_{ab}$, so Eq.~\eqref{eq-gdev} is expressed as
\begin{equation}
    \ddot S_a=\frac{\Omega}{2}\dot N_{ab}S^b+\order{\Omega^2}.
\end{equation}
One can integrate this equation from $u=-\infty$ to a large $u$.
Since the gravitational wave is generally very weak at a large distance from the source, when integrating this equation, one can approximate $S^a$ on the right-hand side as a constant, i.e., $S^a=S^a_{-\infty}$, the initial value.
So one gets the total changes in $\dot S^a$ and $S^a$,
\begin{subequations}
    \label{eq-def-mm}
    \begin{gather}
        \Delta\dot S_a=\Omega \Delta N_{ab}S^b_{-\infty}+\order{\Omega^2},\\
        \Delta S_a=\Omega \Delta c_{ab}S^b_{-\infty}+\order{\Omega^2}.
    \end{gather}
\end{subequations}
Here, in order to get these results, one sets the initial $\dot S^a_{-\infty}=0$.

Now, one can identify the gravitational memory effects by rewriting Eq.~\eqref{eq-def-mm} in the conformal Bondi-Sachs coordinates,
\begin{subequations}
    \label{eq-def-mm-cm}
    \begin{gather}
        \Delta\dot S_A=\Omega  N^+_{AB}S^B_{-\infty}+\order{\Omega^2},\label{eq-cm-vk}\\
        \Delta S_A=\Omega\left(2\sD_{\langle A}\sD_{B\rangle}\Delta \mcC-uN_{AB}^++\mcC^+N_{AB}^+\right)S^B_{-\infty}\nonumber\\
        +\order{\Omega^2},\label{eq-cm-dis}
    \end{gather}
\end{subequations}
where $\Delta \mcC=\mcC^+-\mcC^-$.
Equation~\eqref{eq-cm-vk} represents the velocity kick memory effect, that is, after the emission of the gravitational wave, the relative velocity of the two test particles becomes nonzero.
This memory effect is due to the superboost transition.
This effect also shows up in the displacement $\Delta S_A$ as the second term.
The first term in $\Delta S_A$ is the familiar gravitational memory effect due to the supertranslation transition.
The third term in $\Delta S_A$ is the new nonlinear displacement memory effect owing to the coexistence of the supertranslation and superboost transitions \cite{Compere:2018ylh}.

Now, one can make use of Eq.~\eqref{eq-trs-sh} to derive the transformation rule of $\Delta c_{AB}$ under the (standard) BMS group action, as the 2-metric $q_{AB}$ is the standard one.
First, consider the supertranslation transformation, then, one has
\begin{equation}
    \tilde c_{AB}(\tdu,x)=c_{AB}(u,x)+2\tsD_{\langle A}\tsD_{B\rangle}\mcT.
\end{equation}
Therefore, $\Delta\tilde c_{AB}=\Delta c_{AB}$, invariant.
Second, perform the Lorentz transformation, parameterized by $\Upsilon^A$ with a suitable $\mcW$, which leads to
\begin{equation}
    \tilde c_{AB}(\tdu,\tilde x)=e^\mcW\ijac^C_A\ijac^D_Bc_{CD}(u,x)+2\tilde ue^{-\mcW}\tsD_{\langle A}\tsD_{B\rangle}e^\mcW.
\end{equation}
For a (spatial) rotation, $\mcW=0$, and the last term vanishes.
For a boost, $\mcW\ne0$, but the last term still vanishes.
Thus, one has $\Delta\tilde c_{AB}=e^\mcW\ijac^C_A\ijac^D_B\Delta c_{CD}$.
Although $\Delta c_{AB}$ changes under the Lorentz transformation, it is a Lorentz covariant tensor just like Eq.~\eqref{eq-idxq}.
It is also easy to derive that $\Delta\tilde N_{AB}=\ijac^C_A\ijac^D_B\Delta N_{CD}$ under the BMS transformation.

Previously, one integrated Eq.~\eqref{eq-evo-m} to formally get $\Delta c_{AB}$ \cite{Strominger:2014pwa,Flanagan:2015pxa,Strominger:2018inf,Hou:2020tnd,Tahura:2020vsa,Seraj:2021qja,Hou:2021oxe,Ilkhchi:2025byh}.
In the current work, since one already knows the evolution of $c_{AB}$, given by Eq.~\eqref{eq-cmet-st}, one does not have to integrate Eq.~\eqref{eq-evo-m}.
It is also difficult to directly integrate that equation, as $u\to\pm\infty$, both $\pd_uM$ and $N_{AB}N^{AB}$ approach quantities independent of $u$.
The last term in Eq.~\eqref{eq-evo-m} is always a constant in $u$, but luckily, it is zero for the C-metric.
One possible way to resolve this issue might be to integrate that equation from $u_i$ to $u_f$.
Then, one sends $-u_i$ and $u_f$ to large values, and monitors the change in $\sD^A\sD^B\Delta c_{AB}$.
The part of $\sD^A\sD^B\Delta c_{AB}$ that is linear in $u_f$ gives $-\sD^A\sD^B\Delta N_{AB}^+$, and that constant in $u_f$ and $u_i$ is $\sD^A\sD^B(2\sD_{\langle A}\sD_{B\rangle}\Delta \mcC+\mcC^+N^+_{AB})$.

\section{Conclusion}
\label{sec-conc}

In this work, we generalized the conformal completion formalism to incorporate the recent developments in the fields of the asymptotically flat spacetime and the gravitational memory effect.
The modified conformal completion method permits to define the gravitational vacuum to be dependent on the retarded time $u$ in some simple way.
In particular, the shear tensor $c_{ab}$ shall be linear in $u$.
The conformal structure of the asymptotically flat spacetime is also altered such that the asymptotic symmetry is merely required to preserve the location of $\scri$ and its property of being null.
This allows to enlarge the asymptotic symmetry group, and the Weyl BMS group becomes the symmetry group.
The conformal Bondi-Sachs coordinate system was also constructed, and various quantities are expressed in this coordinate system.
By studying the transformation properties of the shear tensor, we proposed a possible vacuum configuration.
It turned out that the C-metric starts from such a vacuum state, and ends with a different vacuum state.
This result was obtained by first determining the correct conformal factor, and then using the modified conformal completion formalism to analyze the asymptotic properties of the C-metric.
There are two types of the vacuum transition, the supertranslation and the superboost transition.
The former induces the conventional displacement memory effect, and the latter causes the velocity kick memory.
A new nonlinear displacement memory effect arises due to the simultaneous occurrence of the two transitions.

One notable feature of the C-metric is that its 2-metric $q_{AB}$ is always the standard one, and yet, the superboost transition happens.
This is probably because of the conic singularity of the C-metric, and the superboost field $\mcB^+$ is actually singular.
In C-metric, the cosmic string/strut is represented by an infinitely thin line.
But in reality, it shall have a finite width \cite{Hindmarsh:1994re}.
We suspect that the cosmic string/strut extends to the null infinity, and its energy-momentum tensor causes the superboost transition.
This tensor does not appear in, e.g., Eq.~\eqref{eq-evo-m}, due to the infinitely thin line approximation.
Relaxing the approximation demands to solve the (conformal) Einstein's equation with the matter fields, whose falloff behavior might be unconventional.
This would be worthwhile to pursue in future.

The current work on the C-metric, and the previous ones on cosmic strings or gravitational impulsive waves \cite{Strominger:2016wns,Compere:2018ylh}, also suggest to investigate vacuum transitions and gravitational memory effects of some ``exotic'' spacetime, such as the Pleba\'nski–Demia\'nski spacetime \cite{Plebanski:1976gy}.

\begin{acknowledgments}
    This work was supported by the National Natural Science Foundation of China under grant No.~12575062.
\end{acknowledgments}

%
\appendix

\section{Derivation of the evolution equations in the conformal completion formalism}
\label{sec-der}

In this section, we will derive the evolution equations \eqref{eq-evo-m-cc} and \eqref{eq-cucs-cs-ang} within the conformal completion formalism.
One shall make use of the first one in Eq.~\eqref{eq-dics} to get
\begin{equation}
    \label{eq-dics-1}
    (\Pi^{de}+l^dn^e)\nabla_e(\Omega^{-1}\cC_{abcd})=0.
\end{equation}
From this, one derives,
\begin{equation}
    l^dn^e\nabla_e(\Omega^{-1}\cC_{abcd})=-\Pi^{de}\nabla_e(\Omega^{-1}\cC_{abcd}),
\end{equation}
which implies
\begin{equation}
    \begin{split}
        n^e\nabla_e(\Omega^{-1}\cC_{abcd}l^d)- & \Omega^{-1}\cC_{abcd}n^e\nabla_el^d=     \\
        -                                      & \Pi^{de}\nabla_e(\Omega^{-1}\cC_{abcd}).
    \end{split}
\end{equation}
One can check that
\begin{equation}
    n^b\nabla_bl^a\hat=0,
\end{equation}
as $n^b\nabla_bl_a\hat=\lie_nl_a$, and the cut of $\scri$ shall be Lie dragged by the integral curves of $n^a$.
Therefore, on $\scri$, one has
\begin{equation}
    n^e\nabla_e(\Omega^{-1}\cC_{abcd}l^d)\hat=  -\Pi^{de}\nabla_e(\Omega^{-1}\cC_{abcd}).
\end{equation}
Contracting both sides with $n^al^bn^c$, one obtains
\begin{equation}
    \label{eq-lm}
    \begin{split}
        n^a\nabla_a\cM\hat=  -n^al^bn^c\Pi^{de}               & \nabla_e(\Omega^{-1}\cC_{abcd})                  \\
        \hat=                -\Pi^{de}\nabla_e   (\Omega^{-1} & \cC_{abcd}n^al^bn^c)                             \\
                                                              & +\Omega^{-1}\cC_{abcd}n^an^c\Pi^{de}\nabla_el^b.
    \end{split}
\end{equation}
One further shows that
\begin{equation}
    \Pi^{c}{}_a\nabla_cl^b\hat=\Sigma_{ab},
\end{equation}
then, Eq.~\eqref{eq-lm} becomes Eq.~\eqref{eq-evo-m-cc}.

Following the similar idea of obtaining Eq.~\eqref{eq-dics-1}, one can write down a second equation
\begin{equation}
    \label{eq-dics-2}
    (\Pi^{ed}+n^dl^e)\nabla_e(\Omega^{-1}\cC_{abcd})=0.
\end{equation}
This implies that
\begin{equation}
    \label{eq-dics-3}
    l^e\nabla_e(\Omega^{-1}\cC_{abcd}n^d)\hat=-\Pi^{ed}\nabla_e(\Omega^{-1}C_{abcd}).
\end{equation}
Contracting the second in Eq.~\eqref{eq-dics} with $n^cl^bl^dn^e$, one gets
\begin{equation}
    \label{eq-cucs-cs}
    l^bl^dn^en^c\nabla_c(\Omega^{-1}\cC_{abde})\hat=-2l^bl^dn^e\nabla_{[a}(\Omega^{-1}\cC_{b]cde}n^c).
\end{equation}
The left-hand side can be rewritten as
\begin{equation}
    \label{eq-cucs-cs-l}
    l^bl^dn^en^c\nabla_c(\Omega^{-1}\cC_{abde})\hat=n^b\nabla_b\cJ_a.
\end{equation}
The right-hand side of Eq.~\eqref{eq-cucs-cs} is actually a covector intrinsic to $\scri$, so one has
\begin{equation}
    \label{eq-cucs-cs-1}
    n^b\nabla_b\cJ_a\hat=-2\Pi^f{}_al^bl^d\nabla_{[f}(\Omega^{-1}\cC_{b]cde}n^cn^e).
\end{equation}
Now, let us rewrite the right-hand side.
For that, first consider
\begin{equation}
    \label{eq-cucs-cs-r-1}
    \Pi^f{}_al^bl^d\nabla_{f}(\Omega^{-1}\cC_{bcde}n^cn^e)
    \hat=  -2\sD_a\cM+\frac{1}{2}\Sigma_{ab}\cK^{bc}l_c.
\end{equation}
And then, compute
\begin{equation}
    \label{eq-cucs-cs-r-2}
    \Pi^f{}_al^dl^b\nabla_b(\Omega^{-1}\cC_{fcde}n^cn^e)
    \hat=  \Pi^b{}_a\Pi^{cd}\nabla_c\cP_{bd}\hat=\sD^b\cP_{ab}.
\end{equation}
where Eq.~\eqref{eq-dics-3} has been used.
Collect everything together, one obtains Eq.~\eqref{eq-cucs-cs-ang}.

\section{The Weyl tensor in the conformal Bondi-Sachs coordinates}
\label{sec-weyl}

With the conformal metric~\eqref{eq-cmet}, one could compute the components of the Weyl tensor.
The useful components are
\begin{subequations}
    \label{eq-cc-cps}
    \begin{eqnarray}
        \cC_{u\Omega u\Omega}= & -\Omega\left(2M-\frac{1}{4}N^{AB}c_{AB}\right)+\order{\Omega^2},\label{eq-repsi2}    \\
        \cC_{u\Omega\Omega A}= & \Omega N_A+\order{\Omega^2},\label{eq-calc-na}                                       \\
        \cC_{u\Omega uA}=      & \Omega\left(\frac{1}{4}\sD_A\scR-\frac{1}{2}\sD^BN_{AB}\right)+\order{\Omega^2},     \\
        \cC_{uAuB}=            & \frac{\Omega}{2}\pd_u N_{AB}+\order{\Omega^2},                                       \\
        \cC_{u\Omega AB}=      & \Omega\left(\sD_{[A}\sD^Cc_{B]C}-\frac{1}{2}c_{C[A}N_{B]}^C\right)\nonumber\\
        &+\order{\Omega^2}\\
        \cC_{\Omega AuB}=&\Omega \left( \frac{1}{4}c_{AC}N_B^C-Mq_{AB}-\frac{1}{2}\sD_{[A}\sD^Cc_{B]C} \right)\nonumber\\
        &+\order{\Omega^2}.
    \end{eqnarray}
\end{subequations}
The remaining components are related to these via the algebraic properties of $\cC_{abcd}$ \cite{Wald:1984rg}.
These components determine some of the physical Weyl scalars if a suitable Newman-Penrose tetrad basis is chosen \cite{Newman:1961qr,Freidel:2021fxf}.



\bibliography{memcmet_v6.bbl}

\begin{thebibliography}{74}%
\makeatletter
\providecommand \@ifxundefined [1]{%
 \@ifx{#1\undefined}
}%
\providecommand \@ifnum [1]{%
 \ifnum #1\expandafter \@firstoftwo
 \else \expandafter \@secondoftwo
 \fi
}%
\providecommand \@ifx [1]{%
 \ifx #1\expandafter \@firstoftwo
 \else \expandafter \@secondoftwo
 \fi
}%
\providecommand \natexlab [1]{#1}%
\providecommand \enquote  [1]{``#1''}%
\providecommand \bibnamefont  [1]{#1}%
\providecommand \bibfnamefont [1]{#1}%
\providecommand \citenamefont [1]{#1}%
\providecommand \href@noop [0]{\@secondoftwo}%
\providecommand \href [0]{\begingroup \@sanitize@url \@href}%
\providecommand \@href[1]{\@@startlink{#1}\@@href}%
\providecommand \@@href[1]{\endgroup#1\@@endlink}%
\providecommand \@sanitize@url [0]{\catcode `\\12\catcode `\$12\catcode `\&12\catcode `\#12\catcode `\^12\catcode `\_12\catcode `\%12\relax}%
\providecommand \@@startlink[1]{}%
\providecommand \@@endlink[0]{}%
\providecommand \url  [0]{\begingroup\@sanitize@url \@url }%
\providecommand \@url [1]{\endgroup\@href {#1}{\urlprefix }}%
\providecommand \urlprefix  [0]{URL }%
\providecommand \Eprint [0]{\href }%
\providecommand \doibase [0]{https://doi.org/}%
\providecommand \selectlanguage [0]{\@gobble}%
\providecommand \bibinfo  [0]{\@secondoftwo}%
\providecommand \bibfield  [0]{\@secondoftwo}%
\providecommand \translation [1]{[#1]}%
\providecommand \BibitemOpen [0]{}%
\providecommand \bibitemStop [0]{}%
\providecommand \bibitemNoStop [0]{.\EOS\space}%
\providecommand \EOS [0]{\spacefactor3000\relax}%
\providecommand \BibitemShut  [1]{\csname bibitem#1\endcsname}%
\let\auto@bib@innerbib\@empty
\bibitem [{\citenamefont {Zel'dovich}\ and\ \citenamefont {Polnarev}(1974)}]{Zeldovich:1974gvh}%
  \BibitemOpen
  \bibfield  {author} {\bibinfo {author} {\bibfnamefont {Y.~B.}\ \bibnamefont {Zel'dovich}}\ and\ \bibinfo {author} {\bibfnamefont {A.~G.}\ \bibnamefont {Polnarev}},\ }\bibfield  {title} {\bibinfo {title} {{Radiation of gravitational waves by a cluster of superdense stars}},\ }\href@noop {} {\bibfield  {journal} {\bibinfo  {journal} {Sov. Astron.}\ }\textbf {\bibinfo {volume} {18}},\ \bibinfo {pages} {17} (\bibinfo {year} {1974})}\BibitemShut {NoStop}%
\bibitem [{\citenamefont {Braginsky}\ and\ \citenamefont {Grishchuk}(1985)}]{Braginsky:1986ia}%
  \BibitemOpen
  \bibfield  {author} {\bibinfo {author} {\bibfnamefont {V.}~\bibnamefont {Braginsky}}\ and\ \bibinfo {author} {\bibfnamefont {L.}~\bibnamefont {Grishchuk}},\ }\bibfield  {title} {\bibinfo {title} {{Kinematic Resonance and Memory Effect in Free Mass Gravitational Antennas}},\ }\href@noop {} {\bibfield  {journal} {\bibinfo  {journal} {Sov. Phys. JETP}\ }\textbf {\bibinfo {volume} {62}},\ \bibinfo {pages} {427} (\bibinfo {year} {1985})}\BibitemShut {NoStop}%
\bibitem [{\citenamefont {Christodoulou}(1991)}]{Christodoulou1991}%
  \BibitemOpen
  \bibfield  {author} {\bibinfo {author} {\bibfnamefont {D.}~\bibnamefont {Christodoulou}},\ }\bibfield  {title} {\bibinfo {title} {Nonlinear nature of gravitation and gravitational-wave experiments},\ }\href {https://doi.org/10.1103/PhysRevLett.67.1486} {\bibfield  {journal} {\bibinfo  {journal} {Phys. Rev. Lett.}\ }\textbf {\bibinfo {volume} {67}},\ \bibinfo {pages} {1486} (\bibinfo {year} {1991})}\BibitemShut {NoStop}%
\bibitem [{\citenamefont {Thorne}(1992)}]{Thorne:1992sdb}%
  \BibitemOpen
  \bibfield  {author} {\bibinfo {author} {\bibfnamefont {K.~S.}\ \bibnamefont {Thorne}},\ }\bibfield  {title} {\bibinfo {title} {{Gravitational-wave bursts with memory: The Christodoulou effect}},\ }\href {https://doi.org/10.1103/PhysRevD.45.520} {\bibfield  {journal} {\bibinfo  {journal} {Phys. Rev. D}\ }\textbf {\bibinfo {volume} {45}},\ \bibinfo {pages} {520} (\bibinfo {year} {1992})}\BibitemShut {NoStop}%
\bibitem [{\citenamefont {Strominger}\ and\ \citenamefont {Zhiboedov}(2016)}]{Strominger:2014pwa}%
  \BibitemOpen
  \bibfield  {author} {\bibinfo {author} {\bibfnamefont {A.}~\bibnamefont {Strominger}}\ and\ \bibinfo {author} {\bibfnamefont {A.}~\bibnamefont {Zhiboedov}},\ }\bibfield  {title} {\bibinfo {title} {{Gravitational Memory, BMS Supertranslations and Soft Theorems}},\ }\href {https://doi.org/10.1007/JHEP01(2016)086} {\bibfield  {journal} {\bibinfo  {journal} {JHEP}\ }\textbf {\bibinfo {volume} {01}},\ \bibinfo {pages} {086}},\ \Eprint {https://arxiv.org/abs/1411.5745} {arXiv:1411.5745 [hep-th]} \BibitemShut {NoStop}%
\bibitem [{\citenamefont {Flanagan}\ and\ \citenamefont {Nichols}(2017)}]{Flanagan:2015pxa}%
  \BibitemOpen
  \bibfield  {author} {\bibinfo {author} {\bibfnamefont {E.~E.}\ \bibnamefont {Flanagan}}\ and\ \bibinfo {author} {\bibfnamefont {D.~A.}\ \bibnamefont {Nichols}},\ }\bibfield  {title} {\bibinfo {title} {{Conserved charges of the extended Bondi-Metzner-Sachs algebra}},\ }\href {https://doi.org/10.1103/PhysRevD.95.044002} {\bibfield  {journal} {\bibinfo  {journal} {Phys. Rev. D}\ }\textbf {\bibinfo {volume} {95}},\ \bibinfo {pages} {044002} (\bibinfo {year} {2017})},\ \Eprint {https://arxiv.org/abs/1510.03386} {arXiv:1510.03386 [hep-th]} \BibitemShut {NoStop}%
\bibitem [{\citenamefont {Bondi}\ \emph {et~al.}(1962)\citenamefont {Bondi}, \citenamefont {van~der Burg},\ and\ \citenamefont {Metzner}}]{Bondi:1962px}%
  \BibitemOpen
  \bibfield  {author} {\bibinfo {author} {\bibfnamefont {H.}~\bibnamefont {Bondi}}, \bibinfo {author} {\bibfnamefont {M.~G.~J.}\ \bibnamefont {van~der Burg}},\ and\ \bibinfo {author} {\bibfnamefont {A.~W.~K.}\ \bibnamefont {Metzner}},\ }\bibfield  {title} {\bibinfo {title} {{Gravitational waves in general relativity. 7. Waves from axisymmetric isolated systems}},\ }\href {https://doi.org/10.1098/rspa.1962.0161} {\bibfield  {journal} {\bibinfo  {journal} {Proc. Roy. Soc. Lond. A}\ }\textbf {\bibinfo {volume} {269}},\ \bibinfo {pages} {21} (\bibinfo {year} {1962})}\BibitemShut {NoStop}%
\bibitem [{\citenamefont {Sachs}(1962{\natexlab{a}})}]{Sachs:1962wk}%
  \BibitemOpen
  \bibfield  {author} {\bibinfo {author} {\bibfnamefont {R.~K.}\ \bibnamefont {Sachs}},\ }\bibfield  {title} {\bibinfo {title} {{Gravitational waves in general relativity. 8. Waves in asymptotically flat space-times}},\ }\href {https://doi.org/10.1098/rspa.1962.0206} {\bibfield  {journal} {\bibinfo  {journal} {Proc. Roy. Soc. Lond. A}\ }\textbf {\bibinfo {volume} {270}},\ \bibinfo {pages} {103} (\bibinfo {year} {1962}{\natexlab{a}})}\BibitemShut {NoStop}%
\bibitem [{\citenamefont {Barnich}\ and\ \citenamefont {Troessaert}(2010{\natexlab{a}})}]{Barnich:2010eb}%
  \BibitemOpen
  \bibfield  {author} {\bibinfo {author} {\bibfnamefont {G.}~\bibnamefont {Barnich}}\ and\ \bibinfo {author} {\bibfnamefont {C.}~\bibnamefont {Troessaert}},\ }\bibfield  {title} {\bibinfo {title} {{Aspects of the BMS/CFT correspondence}},\ }\href {https://doi.org/10.1007/JHEP05(2010)062} {\bibfield  {journal} {\bibinfo  {journal} {JHEP}\ }\textbf {\bibinfo {volume} {05}},\ \bibinfo {pages} {062}},\ \Eprint {https://arxiv.org/abs/1001.1541} {arXiv:1001.1541 [hep-th]} \BibitemShut {NoStop}%
\bibitem [{\citenamefont {Freidel}\ \emph {et~al.}(2021)\citenamefont {Freidel}, \citenamefont {Oliveri}, \citenamefont {Pranzetti},\ and\ \citenamefont {Speziale}}]{Freidel:2021fxf}%
  \BibitemOpen
  \bibfield  {author} {\bibinfo {author} {\bibfnamefont {L.}~\bibnamefont {Freidel}}, \bibinfo {author} {\bibfnamefont {R.}~\bibnamefont {Oliveri}}, \bibinfo {author} {\bibfnamefont {D.}~\bibnamefont {Pranzetti}},\ and\ \bibinfo {author} {\bibfnamefont {S.}~\bibnamefont {Speziale}},\ }\bibfield  {title} {\bibinfo {title} {{The Weyl BMS group and Einstein's equations}},\ }\href {https://doi.org/10.1007/JHEP07(2021)170} {\bibfield  {journal} {\bibinfo  {journal} {JHEP}\ }\textbf {\bibinfo {volume} {07}},\ \bibinfo {pages} {170}},\ \Eprint {https://arxiv.org/abs/2104.05793} {arXiv:2104.05793 [hep-th]} \BibitemShut {NoStop}%
\bibitem [{\citenamefont {Strominger}(2018)}]{Strominger:2018inf}%
  \BibitemOpen
  \bibfield  {author} {\bibinfo {author} {\bibfnamefont {A.}~\bibnamefont {Strominger}},\ }\href {https://press.princeton.edu/books/hardcover/9780691179506/lectures-on-the-infrared-structure-of-gravity-and-gauge-theory} {\emph {\bibinfo {title} {Lectures on the Infrared Structure of Gravity and Gauge Theory}}}\ (\bibinfo  {publisher} {Princeton University Press},\ \bibinfo {year} {2018})\ \Eprint {https://arxiv.org/abs/1703.05448} {arXiv:1703.05448} \BibitemShut {NoStop}%
\bibitem [{\citenamefont {Favata}(2009{\natexlab{a}})}]{Favata:2008ti}%
  \BibitemOpen
  \bibfield  {author} {\bibinfo {author} {\bibfnamefont {M.}~\bibnamefont {Favata}},\ }\bibfield  {title} {\bibinfo {title} {{Gravitational-wave memory revisited: memory from the merger and recoil of binary black holes}},\ }\href {https://doi.org/10.1088/1742-6596/154/1/012043} {\bibfield  {journal} {\bibinfo  {journal} {J. Phys. Conf. Ser.}\ }\textbf {\bibinfo {volume} {154}},\ \bibinfo {pages} {012043} (\bibinfo {year} {2009}{\natexlab{a}})},\ \Eprint {https://arxiv.org/abs/0811.3451} {arXiv:0811.3451 [astro-ph]} \BibitemShut {NoStop}%
\bibitem [{\citenamefont {Favata}(2009{\natexlab{b}})}]{Favata:2008yd}%
  \BibitemOpen
  \bibfield  {author} {\bibinfo {author} {\bibfnamefont {M.}~\bibnamefont {Favata}},\ }\bibfield  {title} {\bibinfo {title} {{Post-Newtonian corrections to the gravitational-wave memory for quasi-circular, inspiralling compact binaries}},\ }\href {https://doi.org/10.1103/PhysRevD.80.024002} {\bibfield  {journal} {\bibinfo  {journal} {Phys. Rev. D}\ }\textbf {\bibinfo {volume} {80}},\ \bibinfo {pages} {024002} (\bibinfo {year} {2009}{\natexlab{b}})},\ \Eprint {https://arxiv.org/abs/0812.0069} {arXiv:0812.0069 [gr-qc]} \BibitemShut {NoStop}%
\bibitem [{\citenamefont {Favata}(2009{\natexlab{c}})}]{Favata:2009ii}%
  \BibitemOpen
  \bibfield  {author} {\bibinfo {author} {\bibfnamefont {M.}~\bibnamefont {Favata}},\ }\bibfield  {title} {\bibinfo {title} {{Nonlinear gravitational-wave memory from binary black hole mergers}},\ }\href {https://doi.org/10.1088/0004-637X/696/2/L159} {\bibfield  {journal} {\bibinfo  {journal} {Astrophys. J. Lett.}\ }\textbf {\bibinfo {volume} {696}},\ \bibinfo {pages} {L159} (\bibinfo {year} {2009}{\natexlab{c}})},\ \Eprint {https://arxiv.org/abs/0902.3660} {arXiv:0902.3660 [astro-ph.SR]} \BibitemShut {NoStop}%
\bibitem [{\citenamefont {Favata}(2010)}]{Favata:2010zu}%
  \BibitemOpen
  \bibfield  {author} {\bibinfo {author} {\bibfnamefont {M.}~\bibnamefont {Favata}},\ }\bibfield  {title} {\bibinfo {title} {{The gravitational-wave memory effect}},\ }\href {https://doi.org/10.1088/0264-9381/27/8/084036} {\bibfield  {journal} {\bibinfo  {journal} {Class. Quant. Grav.}\ }\textbf {\bibinfo {volume} {27}},\ \bibinfo {pages} {084036} (\bibinfo {year} {2010})},\ \Eprint {https://arxiv.org/abs/1003.3486} {arXiv:1003.3486 [gr-qc]} \BibitemShut {NoStop}%
\bibitem [{\citenamefont {Favata}(2011)}]{Favata:2011qi}%
  \BibitemOpen
  \bibfield  {author} {\bibinfo {author} {\bibfnamefont {M.}~\bibnamefont {Favata}},\ }\bibfield  {title} {\bibinfo {title} {{The Gravitational-wave memory from eccentric binaries}},\ }\href {https://doi.org/10.1103/PhysRevD.84.124013} {\bibfield  {journal} {\bibinfo  {journal} {Phys. Rev. D}\ }\textbf {\bibinfo {volume} {84}},\ \bibinfo {pages} {124013} (\bibinfo {year} {2011})},\ \Eprint {https://arxiv.org/abs/1108.3121} {arXiv:1108.3121 [gr-qc]} \BibitemShut {NoStop}%
\bibitem [{\citenamefont {H\"ubner}\ \emph {et~al.}(2020)\citenamefont {H\"ubner}, \citenamefont {Talbot}, \citenamefont {Lasky},\ and\ \citenamefont {Thrane}}]{Hubner:2019sly}%
  \BibitemOpen
  \bibfield  {author} {\bibinfo {author} {\bibfnamefont {M.}~\bibnamefont {H\"ubner}}, \bibinfo {author} {\bibfnamefont {C.}~\bibnamefont {Talbot}}, \bibinfo {author} {\bibfnamefont {P.~D.}\ \bibnamefont {Lasky}},\ and\ \bibinfo {author} {\bibfnamefont {E.}~\bibnamefont {Thrane}},\ }\bibfield  {title} {\bibinfo {title} {{Measuring gravitational-wave memory in the first LIGO/Virgo gravitational-wave transient catalog}},\ }\href {https://doi.org/10.1103/PhysRevD.101.023011} {\bibfield  {journal} {\bibinfo  {journal} {Phys. Rev. D}\ }\textbf {\bibinfo {volume} {101}},\ \bibinfo {pages} {023011} (\bibinfo {year} {2020})},\ \Eprint {https://arxiv.org/abs/1911.12496} {arXiv:1911.12496 [astro-ph.HE]} \BibitemShut {NoStop}%
\bibitem [{\citenamefont {Grant}\ and\ \citenamefont {Nichols}(2023)}]{Grant:2022bla}%
  \BibitemOpen
  \bibfield  {author} {\bibinfo {author} {\bibfnamefont {A.~M.}\ \bibnamefont {Grant}}\ and\ \bibinfo {author} {\bibfnamefont {D.~A.}\ \bibnamefont {Nichols}},\ }\bibfield  {title} {\bibinfo {title} {{Outlook for detecting the gravitational-wave displacement and spin memory effects with current and future gravitational-wave detectors}},\ }\href {https://doi.org/10.1103/PhysRevD.107.064056} {\bibfield  {journal} {\bibinfo  {journal} {Phys. Rev. D}\ }\textbf {\bibinfo {volume} {107}},\ \bibinfo {pages} {064056} (\bibinfo {year} {2023})},\ \bibinfo {note} {[Erratum: Phys.Rev.D 108, 029901 (2023)]},\ \Eprint {https://arxiv.org/abs/2210.16266} {arXiv:2210.16266 [gr-qc]} \BibitemShut {NoStop}%
\bibitem [{\citenamefont {Sun}\ \emph {et~al.}(2023)\citenamefont {Sun}, \citenamefont {Shi}, \citenamefont {Zhang},\ and\ \citenamefont {Mei}}]{Sun:2022pvh}%
  \BibitemOpen
  \bibfield  {author} {\bibinfo {author} {\bibfnamefont {S.}~\bibnamefont {Sun}}, \bibinfo {author} {\bibfnamefont {C.}~\bibnamefont {Shi}}, \bibinfo {author} {\bibfnamefont {J.-d.}\ \bibnamefont {Zhang}},\ and\ \bibinfo {author} {\bibfnamefont {J.}~\bibnamefont {Mei}},\ }\bibfield  {title} {\bibinfo {title} {{Detecting the gravitational wave memory effect with TianQin}},\ }\href {https://doi.org/10.1103/PhysRevD.107.044023} {\bibfield  {journal} {\bibinfo  {journal} {Phys. Rev. D}\ }\textbf {\bibinfo {volume} {107}},\ \bibinfo {pages} {044023} (\bibinfo {year} {2023})},\ \Eprint {https://arxiv.org/abs/2207.13009} {arXiv:2207.13009 [gr-qc]} \BibitemShut {NoStop}%
\bibitem [{\citenamefont {Gasparotto}\ \emph {et~al.}(2023)\citenamefont {Gasparotto}, \citenamefont {Vicente}, \citenamefont {Blas}, \citenamefont {Jenkins},\ and\ \citenamefont {Barausse}}]{Gasparotto:2023fcg}%
  \BibitemOpen
  \bibfield  {author} {\bibinfo {author} {\bibfnamefont {S.}~\bibnamefont {Gasparotto}}, \bibinfo {author} {\bibfnamefont {R.}~\bibnamefont {Vicente}}, \bibinfo {author} {\bibfnamefont {D.}~\bibnamefont {Blas}}, \bibinfo {author} {\bibfnamefont {A.~C.}\ \bibnamefont {Jenkins}},\ and\ \bibinfo {author} {\bibfnamefont {E.}~\bibnamefont {Barausse}},\ }\bibfield  {title} {\bibinfo {title} {{Can gravitational-wave memory help constrain binary black-hole parameters? A LISA case study}},\ }\href {https://doi.org/10.1103/PhysRevD.107.124033} {\bibfield  {journal} {\bibinfo  {journal} {Phys. Rev. D}\ }\textbf {\bibinfo {volume} {107}},\ \bibinfo {pages} {124033} (\bibinfo {year} {2023})},\ \Eprint {https://arxiv.org/abs/2301.13228} {arXiv:2301.13228 [gr-qc]} \BibitemShut {NoStop}%
\bibitem [{\citenamefont {Inchausp{\'e}}\ \emph {et~al.}(2025)\citenamefont {Inchausp{\'e}}, \citenamefont {Gasparotto}, \citenamefont {Blas}, \citenamefont {Heisenberg}, \citenamefont {Zosso},\ and\ \citenamefont {Tiwari}}]{Inchauspe:2024ibs}%
  \BibitemOpen
  \bibfield  {author} {\bibinfo {author} {\bibfnamefont {H.}~\bibnamefont {Inchausp{\'e}}}, \bibinfo {author} {\bibfnamefont {S.}~\bibnamefont {Gasparotto}}, \bibinfo {author} {\bibfnamefont {D.}~\bibnamefont {Blas}}, \bibinfo {author} {\bibfnamefont {L.}~\bibnamefont {Heisenberg}}, \bibinfo {author} {\bibfnamefont {J.}~\bibnamefont {Zosso}},\ and\ \bibinfo {author} {\bibfnamefont {S.}~\bibnamefont {Tiwari}},\ }\bibfield  {title} {\bibinfo {title} {{Measuring gravitational wave memory with LISA}},\ }\href {https://doi.org/10.1103/PhysRevD.111.044044} {\bibfield  {journal} {\bibinfo  {journal} {Phys. Rev. D}\ }\textbf {\bibinfo {volume} {111}},\ \bibinfo {pages} {044044} (\bibinfo {year} {2025})},\ \Eprint {https://arxiv.org/abs/2406.09228} {arXiv:2406.09228 [gr-qc]} \BibitemShut {NoStop}%
\bibitem [{\citenamefont {Hou}\ \emph {et~al.}(2025{\natexlab{a}})\citenamefont {Hou}, \citenamefont {Zhao}, \citenamefont {Cao},\ and\ \citenamefont {Zhu}}]{Hou:2024rgo}%
  \BibitemOpen
  \bibfield  {author} {\bibinfo {author} {\bibfnamefont {S.}~\bibnamefont {Hou}}, \bibinfo {author} {\bibfnamefont {Z.-C.}\ \bibnamefont {Zhao}}, \bibinfo {author} {\bibfnamefont {Z.}~\bibnamefont {Cao}},\ and\ \bibinfo {author} {\bibfnamefont {Z.-H.}\ \bibnamefont {Zhu}},\ }\bibfield  {title} {\bibinfo {title} {{Space-Borne Interferometers to Detect Thousands of Memory Signals Emitted by Stellar-Mass Binary Black Holes}},\ }\href {https://doi.org/10.1088/0256-307X/42/10/101101} {\bibfield  {journal} {\bibinfo  {journal} {Chin. Phys. Lett.}\ }\textbf {\bibinfo {volume} {42}},\ \bibinfo {pages} {101101} (\bibinfo {year} {2025}{\natexlab{a}})},\ \Eprint {https://arxiv.org/abs/2411.18053} {arXiv:2411.18053 [gr-qc]} \BibitemShut {NoStop}%
\bibitem [{\citenamefont {Compère}\ \emph {et~al.}(2018)\citenamefont {Compère}, \citenamefont {Fiorucci},\ and\ \citenamefont {Ruzziconi}}]{Compere:2018ylh}%
  \BibitemOpen
  \bibfield  {author} {\bibinfo {author} {\bibfnamefont {G.}~\bibnamefont {Compère}}, \bibinfo {author} {\bibfnamefont {A.}~\bibnamefont {Fiorucci}},\ and\ \bibinfo {author} {\bibfnamefont {R.}~\bibnamefont {Ruzziconi}},\ }\bibfield  {title} {\bibinfo {title} {{Superboost transitions, refraction memory and super-Lorentz charge algebra}},\ }\href {https://doi.org/10.1007/JHEP11(2018)200} {\bibfield  {journal} {\bibinfo  {journal} {JHEP}\ }\textbf {\bibinfo {volume} {11}},\ \bibinfo {pages} {200}},\ \bibinfo {note} {[Erratum: JHEP 04, 172 (2020)]},\ \Eprint {https://arxiv.org/abs/1810.00377} {arXiv:1810.00377 [hep-th]} \BibitemShut {NoStop}%
\bibitem [{\citenamefont {Penrose}(1963)}]{Penrose:1962ij}%
  \BibitemOpen
  \bibfield  {author} {\bibinfo {author} {\bibfnamefont {R.}~\bibnamefont {Penrose}},\ }\bibfield  {title} {\bibinfo {title} {{Asymptotic properties of fields and space-times}},\ }\href {https://doi.org/10.1103/PhysRevLett.10.66} {\bibfield  {journal} {\bibinfo  {journal} {Phys.\ Rev.\ Lett.}\ }\textbf {\bibinfo {volume} {10}},\ \bibinfo {pages} {66} (\bibinfo {year} {1963})}\BibitemShut {NoStop}%
\bibitem [{\citenamefont {Penrose}(1965)}]{Penrose:1965am}%
  \BibitemOpen
  \bibfield  {author} {\bibinfo {author} {\bibfnamefont {R.}~\bibnamefont {Penrose}},\ }\bibfield  {title} {\bibinfo {title} {{Zero rest mass fields including gravitation: Asymptotic behavior}},\ }\href {https://doi.org/10.1098/rspa.1965.0058} {\bibfield  {journal} {\bibinfo  {journal} {Proc. Roy. Soc. Lond. A}\ }\textbf {\bibinfo {volume} {284}},\ \bibinfo {pages} {159} (\bibinfo {year} {1965})}\BibitemShut {NoStop}%
\bibitem [{\citenamefont {Wald}(1984)}]{Wald:1984rg}%
  \BibitemOpen
  \bibfield  {author} {\bibinfo {author} {\bibfnamefont {R.~M.}\ \bibnamefont {Wald}},\ }\href {https://doi.org/10.7208/chicago/9780226870373.001.0001} {\emph {\bibinfo {title} {{General Relativity}}}}\ (\bibinfo  {publisher} {University of Chicago Press},\ \bibinfo {address} {Chicago, IL},\ \bibinfo {year} {1984})\BibitemShut {NoStop}%
\bibitem [{\citenamefont {Sachs}(1962{\natexlab{b}})}]{Sachs:1962zza}%
  \BibitemOpen
  \bibfield  {author} {\bibinfo {author} {\bibfnamefont {R.}~\bibnamefont {Sachs}},\ }\bibfield  {title} {\bibinfo {title} {{Asymptotic symmetries in gravitational theory}},\ }\href {https://doi.org/10.1103/PhysRev.128.2851} {\bibfield  {journal} {\bibinfo  {journal} {Phys. Rev.}\ }\textbf {\bibinfo {volume} {128}},\ \bibinfo {pages} {2851} (\bibinfo {year} {1962}{\natexlab{b}})}\BibitemShut {NoStop}%
\bibitem [{\citenamefont {{Weinberg}}(1965)}]{Weinberg:1965s}%
  \BibitemOpen
  \bibfield  {author} {\bibinfo {author} {\bibfnamefont {S.}~\bibnamefont {{Weinberg}}},\ }\bibfield  {title} {\bibinfo {title} {{Infrared Photons and Gravitons}},\ }\href {https://doi.org/10.1103/PhysRev.140.B516} {\bibfield  {journal} {\bibinfo  {journal} {Phys. Rev.}\ }\textbf {\bibinfo {volume} {140}},\ \bibinfo {pages} {B516} (\bibinfo {year} {1965})}\BibitemShut {NoStop}%
\bibitem [{\citenamefont {He}\ \emph {et~al.}(2015)\citenamefont {He}, \citenamefont {Lysov}, \citenamefont {Mitra},\ and\ \citenamefont {Strominger}}]{He:2014laa}%
  \BibitemOpen
  \bibfield  {author} {\bibinfo {author} {\bibfnamefont {T.}~\bibnamefont {He}}, \bibinfo {author} {\bibfnamefont {V.}~\bibnamefont {Lysov}}, \bibinfo {author} {\bibfnamefont {P.}~\bibnamefont {Mitra}},\ and\ \bibinfo {author} {\bibfnamefont {A.}~\bibnamefont {Strominger}},\ }\bibfield  {title} {\bibinfo {title} {{BMS supertranslations and Weinberg's soft graviton theorem}},\ }\href {https://doi.org/10.1007/JHEP05(2015)151} {\bibfield  {journal} {\bibinfo  {journal} {JHEP}\ }\textbf {\bibinfo {volume} {05}},\ \bibinfo {pages} {151}},\ \Eprint {https://arxiv.org/abs/1401.7026} {arXiv:1401.7026 [hep-th]} \BibitemShut {NoStop}%
\bibitem [{\citenamefont {Pasterski}\ \emph {et~al.}(2016)\citenamefont {Pasterski}, \citenamefont {Strominger},\ and\ \citenamefont {Zhiboedov}}]{Pasterski:2015tva}%
  \BibitemOpen
  \bibfield  {author} {\bibinfo {author} {\bibfnamefont {S.}~\bibnamefont {Pasterski}}, \bibinfo {author} {\bibfnamefont {A.}~\bibnamefont {Strominger}},\ and\ \bibinfo {author} {\bibfnamefont {A.}~\bibnamefont {Zhiboedov}},\ }\bibfield  {title} {\bibinfo {title} {{New Gravitational Memories}},\ }\href {https://doi.org/10.1007/JHEP12(2016)053} {\bibfield  {journal} {\bibinfo  {journal} {JHEP}\ }\textbf {\bibinfo {volume} {12}},\ \bibinfo {pages} {053}},\ \Eprint {https://arxiv.org/abs/1502.06120} {arXiv:1502.06120 [hep-th]} \BibitemShut {NoStop}%
\bibitem [{\citenamefont {Nichols}(2018)}]{Nichols:2018qac}%
  \BibitemOpen
  \bibfield  {author} {\bibinfo {author} {\bibfnamefont {D.~A.}\ \bibnamefont {Nichols}},\ }\bibfield  {title} {\bibinfo {title} {{Center-of-mass angular momentum and memory effect in asymptotically flat spacetimes}},\ }\href {https://doi.org/10.1103/PhysRevD.98.064032} {\bibfield  {journal} {\bibinfo  {journal} {Phys. Rev. D}\ }\textbf {\bibinfo {volume} {98}},\ \bibinfo {pages} {064032} (\bibinfo {year} {2018})},\ \Eprint {https://arxiv.org/abs/1807.08767} {arXiv:1807.08767 [gr-qc]} \BibitemShut {NoStop}%
\bibitem [{\citenamefont {Barnich}\ and\ \citenamefont {Troessaert}(2010{\natexlab{b}})}]{Barnich:2009se}%
  \BibitemOpen
  \bibfield  {author} {\bibinfo {author} {\bibfnamefont {G.}~\bibnamefont {Barnich}}\ and\ \bibinfo {author} {\bibfnamefont {C.}~\bibnamefont {Troessaert}},\ }\bibfield  {title} {\bibinfo {title} {{Symmetries of asymptotically flat 4 dimensional spacetimes at null infinity revisited}},\ }\href {https://doi.org/10.1103/PhysRevLett.105.111103} {\bibfield  {journal} {\bibinfo  {journal} {Phys. Rev. Lett.}\ }\textbf {\bibinfo {volume} {105}},\ \bibinfo {pages} {111103} (\bibinfo {year} {2010}{\natexlab{b}})},\ \Eprint {https://arxiv.org/abs/0909.2617} {arXiv:0909.2617 [gr-qc]} \BibitemShut {NoStop}%
\bibitem [{\citenamefont {Barnich}\ and\ \citenamefont {Troessaert}(2010{\natexlab{c}})}]{Barnich:2011ct}%
  \BibitemOpen
  \bibfield  {author} {\bibinfo {author} {\bibfnamefont {G.}~\bibnamefont {Barnich}}\ and\ \bibinfo {author} {\bibfnamefont {C.}~\bibnamefont {Troessaert}},\ }\bibfield  {title} {\bibinfo {title} {{Supertranslations call for superrotations}},\ }\bibfield  {booktitle} {\emph {\bibinfo {booktitle} {{Proceedings, Satellite Workshop on Non Commutative Field Theory and Gravity : 10th Hellenic School and Workshops on Elementary Particle Physics and Gravity (CORFU2010-NC): Corfu 2010, Greece, September 8-12, 2010}}},\ }\href {https://doi.org/10.22323/1.127.0010} {\bibfield  {journal} {\bibinfo  {journal} {PoS}\ }\textbf {\bibinfo {volume} {CNCFG2010}},\ \bibinfo {pages} {010} (\bibinfo {year} {2010}{\natexlab{c}})},\ \bibinfo {note} {[Ann. U. Craiova Phys.21,S11(2011)]},\ \Eprint {https://arxiv.org/abs/1102.4632} {arXiv:1102.4632 [gr-qc]} \BibitemShut {NoStop}%
\bibitem [{\citenamefont {Campiglia}\ and\ \citenamefont {Laddha}(2014)}]{Campiglia:2014yka}%
  \BibitemOpen
  \bibfield  {author} {\bibinfo {author} {\bibfnamefont {M.}~\bibnamefont {Campiglia}}\ and\ \bibinfo {author} {\bibfnamefont {A.}~\bibnamefont {Laddha}},\ }\bibfield  {title} {\bibinfo {title} {{Asymptotic symmetries and subleading soft graviton theorem}},\ }\href {https://doi.org/10.1103/PhysRevD.90.124028} {\bibfield  {journal} {\bibinfo  {journal} {Phys. Rev. D}\ }\textbf {\bibinfo {volume} {90}},\ \bibinfo {pages} {124028} (\bibinfo {year} {2014})},\ \Eprint {https://arxiv.org/abs/1408.2228} {arXiv:1408.2228 [hep-th]} \BibitemShut {NoStop}%
\bibitem [{\citenamefont {Campiglia}\ and\ \citenamefont {Laddha}(2015)}]{Campiglia:2015yka}%
  \BibitemOpen
  \bibfield  {author} {\bibinfo {author} {\bibfnamefont {M.}~\bibnamefont {Campiglia}}\ and\ \bibinfo {author} {\bibfnamefont {A.}~\bibnamefont {Laddha}},\ }\bibfield  {title} {\bibinfo {title} {{New symmetries for the Gravitational S-matrix}},\ }\href {https://doi.org/10.1007/JHEP04(2015)076} {\bibfield  {journal} {\bibinfo  {journal} {JHEP}\ }\textbf {\bibinfo {volume} {04}},\ \bibinfo {pages} {076}},\ \Eprint {https://arxiv.org/abs/1502.02318} {arXiv:1502.02318 [hep-th]} \BibitemShut {NoStop}%
\bibitem [{\citenamefont {Campiglia}\ and\ \citenamefont {Peraza}(2020)}]{Campiglia:2020qvc}%
  \BibitemOpen
  \bibfield  {author} {\bibinfo {author} {\bibfnamefont {M.}~\bibnamefont {Campiglia}}\ and\ \bibinfo {author} {\bibfnamefont {J.}~\bibnamefont {Peraza}},\ }\bibfield  {title} {\bibinfo {title} {{Generalized BMS charge algebra}},\ }\href {https://doi.org/10.1103/PhysRevD.101.104039} {\bibfield  {journal} {\bibinfo  {journal} {Phys. Rev. D}\ }\textbf {\bibinfo {volume} {101}},\ \bibinfo {pages} {104039} (\bibinfo {year} {2020})},\ \Eprint {https://arxiv.org/abs/2002.06691} {arXiv:2002.06691 [gr-qc]} \BibitemShut {NoStop}%
\bibitem [{\citenamefont {Herfray}(2020)}]{Herfray:2020rvq}%
  \BibitemOpen
  \bibfield  {author} {\bibinfo {author} {\bibfnamefont {Y.}~\bibnamefont {Herfray}},\ }\bibfield  {title} {\bibinfo {title} {Asymptotic shear and the intrinsic conformal geometry of null-infinity},\ }\href {https://doi.org/10.1063/5.0003616} {\bibfield  {journal} {\bibinfo  {journal} {J. Math. Phys.}\ }\textbf {\bibinfo {volume} {61}},\ \bibinfo {pages} {072502} (\bibinfo {year} {2020})},\ \Eprint {https://arxiv.org/abs/2001.01281} {arXiv:2001.01281 [gr-qc]} \BibitemShut {NoStop}%
\bibitem [{\citenamefont {Comp\`ere}\ and\ \citenamefont {Long}(2016)}]{Compere:2016hzt}%
  \BibitemOpen
  \bibfield  {author} {\bibinfo {author} {\bibfnamefont {G.}~\bibnamefont {Comp\`ere}}\ and\ \bibinfo {author} {\bibfnamefont {J.}~\bibnamefont {Long}},\ }\bibfield  {title} {\bibinfo {title} {{Classical static final state of collapse with supertranslation memory}},\ }\href {https://doi.org/10.1088/0264-9381/33/19/195001} {\bibfield  {journal} {\bibinfo  {journal} {Class. Quant. Grav.}\ }\textbf {\bibinfo {volume} {33}},\ \bibinfo {pages} {195001} (\bibinfo {year} {2016})},\ \Eprint {https://arxiv.org/abs/1602.05197} {arXiv:1602.05197 [gr-qc]} \BibitemShut {NoStop}%
\bibitem [{\citenamefont {Hou}\ \emph {et~al.}(2025{\natexlab{b}})\citenamefont {Hou}, \citenamefont {Lin},\ and\ \citenamefont {Zhu}}]{Hou:2024odb}%
  \BibitemOpen
  \bibfield  {author} {\bibinfo {author} {\bibfnamefont {S.}~\bibnamefont {Hou}}, \bibinfo {author} {\bibfnamefont {K.}~\bibnamefont {Lin}},\ and\ \bibinfo {author} {\bibfnamefont {Z.-H.}\ \bibnamefont {Zhu}},\ }\bibfield  {title} {\bibinfo {title} {{Finitely supertranslated Schwarzschild black hole and its perturbations}},\ }\href {https://doi.org/10.1103/PhysRevD.111.044029} {\bibfield  {journal} {\bibinfo  {journal} {Phys. Rev. D}\ }\textbf {\bibinfo {volume} {111}},\ \bibinfo {pages} {044029} (\bibinfo {year} {2025}{\natexlab{b}})},\ \Eprint {https://arxiv.org/abs/2410.12310} {arXiv:2410.12310 [gr-qc]} \BibitemShut {NoStop}%
\bibitem [{\citenamefont {Hou}\ and\ \citenamefont {Zhu}(2026)}]{Hou:2026mtu}%
  \BibitemOpen
  \bibfield  {author} {\bibinfo {author} {\bibfnamefont {S.}~\bibnamefont {Hou}}\ and\ \bibinfo {author} {\bibfnamefont {Z.-H.}\ \bibnamefont {Zhu}},\ }\bibfield  {title} {\bibinfo {title} {{Shaving off soft hairs and black hole image memory effect}},\ }\href {https://doi.org/10.1103/rrj4-c8l2} {\bibfield  {journal} {\bibinfo  {journal} {Phys. Rev. D}\ }\textbf {\bibinfo {volume} {113}},\ \bibinfo {pages} {124028} (\bibinfo {year} {2026})},\ \Eprint {https://arxiv.org/abs/2603.12670} {arXiv:2603.12670 [gr-qc]} \BibitemShut {NoStop}%
\bibitem [{\citenamefont {Flanagan}\ and\ \citenamefont {Nichols}(2024)}]{Flanagan:2023jio}%
  \BibitemOpen
  \bibfield  {author} {\bibinfo {author} {\bibfnamefont {E.~E.}\ \bibnamefont {Flanagan}}\ and\ \bibinfo {author} {\bibfnamefont {D.~A.}\ \bibnamefont {Nichols}},\ }\bibfield  {title} {\bibinfo {title} {{Fully nonlinear transformations of the Weyl-Bondi-Metzner-Sachs asymptotic symmetry group}},\ }\href {https://doi.org/10.1007/JHEP03(2024)120} {\bibfield  {journal} {\bibinfo  {journal} {JHEP}\ }\textbf {\bibinfo {volume} {03}},\ \bibinfo {pages} {120}},\ \Eprint {https://arxiv.org/abs/2311.03130} {arXiv:2311.03130 [gr-qc]} \BibitemShut {NoStop}%
\bibitem [{\citenamefont {Penrose}(1972)}]{penrose1972geometry}%
  \BibitemOpen
  \bibfield  {author} {\bibinfo {author} {\bibfnamefont {R.}~\bibnamefont {Penrose}},\ }\bibfield  {title} {\bibinfo {title} {The geometry of impulsive gravitational waves},\ }in\ \href@noop {} {\emph {\bibinfo {booktitle} {General Relativity, Papers in Honour of J.L. Synge}}}\ (\bibinfo  {publisher} {Clarendon Press},\ \bibinfo {year} {1972})\ p.\ \bibinfo {pages} {101}\BibitemShut {NoStop}%
\bibitem [{\citenamefont {Nutku}\ and\ \citenamefont {Penrose}(1992)}]{nutku1992on}%
  \BibitemOpen
  \bibfield  {author} {\bibinfo {author} {\bibfnamefont {Y.}~\bibnamefont {Nutku}}\ and\ \bibinfo {author} {\bibfnamefont {R.}~\bibnamefont {Penrose}},\ }\bibfield  {title} {\bibinfo {title} {On impulsive gravitational waves},\ }\href@noop {} {\bibfield  {journal} {\bibinfo  {journal} {Twistor Newslett.}\ }\textbf {\bibinfo {volume} {34}},\ \bibinfo {pages} {9} (\bibinfo {year} {1992})}\BibitemShut {NoStop}%
\bibitem [{\citenamefont {Strominger}\ and\ \citenamefont {Zhiboedov}(2017)}]{Strominger:2016wns}%
  \BibitemOpen
  \bibfield  {author} {\bibinfo {author} {\bibfnamefont {A.}~\bibnamefont {Strominger}}\ and\ \bibinfo {author} {\bibfnamefont {A.}~\bibnamefont {Zhiboedov}},\ }\bibfield  {title} {\bibinfo {title} {{Superrotations and Black Hole Pair Creation}},\ }\href {https://doi.org/10.1088/1361-6382/aa5b5f} {\bibfield  {journal} {\bibinfo  {journal} {Class. Quant. Grav.}\ }\textbf {\bibinfo {volume} {34}},\ \bibinfo {pages} {064002} (\bibinfo {year} {2017})},\ \Eprint {https://arxiv.org/abs/1610.00639} {arXiv:1610.00639 [hep-th]} \BibitemShut {NoStop}%
\bibitem [{\citenamefont {Weyl}(1917)}]{Weyl:1917gp}%
  \BibitemOpen
  \bibfield  {author} {\bibinfo {author} {\bibfnamefont {H.}~\bibnamefont {Weyl}},\ }\bibfield  {title} {\bibinfo {title} {{The theory of gravitation}},\ }\href {https://doi.org/10.1007/s10714-011-1310-7} {\bibfield  {journal} {\bibinfo  {journal} {Annalen Phys.}\ }\textbf {\bibinfo {volume} {54}},\ \bibinfo {pages} {117} (\bibinfo {year} {1917})}\BibitemShut {NoStop}%
\bibitem [{\citenamefont {Kinnersley}\ and\ \citenamefont {Walker}(1970)}]{Kinnersley:1970zw}%
  \BibitemOpen
  \bibfield  {author} {\bibinfo {author} {\bibfnamefont {W.}~\bibnamefont {Kinnersley}}\ and\ \bibinfo {author} {\bibfnamefont {M.}~\bibnamefont {Walker}},\ }\bibfield  {title} {\bibinfo {title} {{Uniformly accelerating charged mass in general relativity}},\ }\href {https://doi.org/10.1103/PhysRevD.2.1359} {\bibfield  {journal} {\bibinfo  {journal} {Phys. Rev. D}\ }\textbf {\bibinfo {volume} {2}},\ \bibinfo {pages} {1359} (\bibinfo {year} {1970})}\BibitemShut {NoStop}%
\bibitem [{\citenamefont {Bonnor}(1983)}]{bonnor1983cmet}%
  \BibitemOpen
  \bibfield  {author} {\bibinfo {author} {\bibfnamefont {W.~B.}\ \bibnamefont {Bonnor}},\ }\bibfield  {title} {\bibinfo {title} {The sources of the vacuum {{C}}-metric},\ }\href {https://doi.org/10.1007/BF00759569} {\bibfield  {journal} {\bibinfo  {journal} {General Relativity and Gravitation}\ }\textbf {\bibinfo {volume} {15}},\ \bibinfo {pages} {535} (\bibinfo {year} {1983})}\BibitemShut {NoStop}%
\bibitem [{\citenamefont {Hong}\ and\ \citenamefont {Teo}(2003)}]{Hong:2003gx}%
  \BibitemOpen
  \bibfield  {author} {\bibinfo {author} {\bibfnamefont {K.}~\bibnamefont {Hong}}\ and\ \bibinfo {author} {\bibfnamefont {E.}~\bibnamefont {Teo}},\ }\bibfield  {title} {\bibinfo {title} {{A New form of the C metric}},\ }\href {https://doi.org/10.1088/0264-9381/20/14/321} {\bibfield  {journal} {\bibinfo  {journal} {Class. Quant. Grav.}\ }\textbf {\bibinfo {volume} {20}},\ \bibinfo {pages} {3269} (\bibinfo {year} {2003})},\ \Eprint {https://arxiv.org/abs/gr-qc/0305089} {arXiv:gr-qc/0305089} \BibitemShut {NoStop}%
\bibitem [{\citenamefont {Sladek}\ and\ \citenamefont {Finley}(2010)}]{Sladek:2010wy}%
  \BibitemOpen
  \bibfield  {author} {\bibinfo {author} {\bibfnamefont {P.}~\bibnamefont {Sladek}}\ and\ \bibinfo {author} {\bibfnamefont {J.~D.}\ \bibnamefont {Finley}, \bibfnamefont {III}},\ }\bibfield  {title} {\bibinfo {title} {{Asymptotic properties of the C-Metric}},\ }\href {https://doi.org/10.1088/0264-9381/27/20/205020} {\bibfield  {journal} {\bibinfo  {journal} {Class. Quant. Grav.}\ }\textbf {\bibinfo {volume} {27}},\ \bibinfo {pages} {205020} (\bibinfo {year} {2010})},\ \Eprint {https://arxiv.org/abs/1003.1471} {arXiv:1003.1471 [gr-qc]} \BibitemShut {NoStop}%
\bibitem [{Note1()}]{Note1}%
  \BibitemOpen
  \bibinfo {note} {``Superrotation'' used in Ref.~\cite {Strominger:2016wns} is actually the superboost in Ref.~\cite {Compere:2018ylh}.}\BibitemShut {Stop}%
\bibitem [{\citenamefont {Tafel}\ and\ \citenamefont {Pukas}(2000)}]{Tafel:2000bsp}%
  \BibitemOpen
  \bibfield  {author} {\bibinfo {author} {\bibfnamefont {J.}~\bibnamefont {Tafel}}\ and\ \bibinfo {author} {\bibfnamefont {S.}~\bibnamefont {Pukas}},\ }\bibfield  {title} {\bibinfo {title} {{Comparison of the Bondi-Sachs and Penrose approaches to asymptotic flatness}},\ }\href {https://doi.org/10.1088/0264-9381/17/6/316} {\bibfield  {journal} {\bibinfo  {journal} {Classical and Quantum Gravity}\ }\textbf {\bibinfo {volume} {17}},\ \bibinfo {pages} {1559} (\bibinfo {year} {2000})}\BibitemShut {NoStop}%
\bibitem [{\citenamefont {Tafel}(2000)}]{tafelBondiMassTerms2000}%
  \BibitemOpen
  \bibfield  {author} {\bibinfo {author} {\bibfnamefont {J.}~\bibnamefont {Tafel}},\ }\bibfield  {title} {\bibinfo {title} {Bondi mass in terms of the {{Penrose}} conformal factor},\ }\href {https://doi.org/10.1088/0264-9381/17/21/304} {\bibfield  {journal} {\bibinfo  {journal} {Classical and Quantum Gravity}\ }\textbf {\bibinfo {volume} {17}},\ \bibinfo {pages} {4397} (\bibinfo {year} {2000})}\BibitemShut {NoStop}%
\bibitem [{\citenamefont {Geroch}(1977)}]{Geroch1977}%
  \BibitemOpen
  \bibfield  {author} {\bibinfo {author} {\bibfnamefont {R.}~\bibnamefont {Geroch}},\ }\bibinfo {title} {Asymptotic structure of space-time},\ in\ \href {https://doi.org/10.1007/978-1-4684-2343-3_1} {\emph {\bibinfo {booktitle} {Asymptotic Structure of Space-Time}}},\ \bibinfo {editor} {edited by\ \bibinfo {editor} {\bibfnamefont {F.~P.}\ \bibnamefont {Esposito}}\ and\ \bibinfo {editor} {\bibfnamefont {L.}~\bibnamefont {Witten}}}\ (\bibinfo  {publisher} {Springer US},\ \bibinfo {address} {Boston, MA},\ \bibinfo {year} {1977})\ pp.\ \bibinfo {pages} {1--105}\BibitemShut {NoStop}%
\bibitem [{\citenamefont {Ashtekar}(1981)}]{Ashtekar:1981hw}%
  \BibitemOpen
  \bibfield  {author} {\bibinfo {author} {\bibfnamefont {A.}~\bibnamefont {Ashtekar}},\ }\bibfield  {title} {\bibinfo {title} {{Radiative Degrees of Freedom of the Gravitational Field in Exact General Relativity}},\ }\href {https://doi.org/10.1063/1.525169} {\bibfield  {journal} {\bibinfo  {journal} {J. Math. Phys.}\ }\textbf {\bibinfo {volume} {22}},\ \bibinfo {pages} {2885} (\bibinfo {year} {1981})}\BibitemShut {NoStop}%
\bibitem [{\citenamefont {Ashtekar}(2015)}]{Ashtekar:2014zsa}%
  \BibitemOpen
  \bibfield  {author} {\bibinfo {author} {\bibfnamefont {A.}~\bibnamefont {Ashtekar}},\ }\bibfield  {title} {\bibinfo {title} {{Geometry and physics of null infinity}},\ }\href {https://doi.org/10.4310/sdg.2015.v20.n1.a5} {\bibfield  {journal} {\bibinfo  {journal} {Surveys Diff. Geom.}\ }\textbf {\bibinfo {volume} {20}},\ \bibinfo {pages} {99} (\bibinfo {year} {2015})},\ \Eprint {https://arxiv.org/abs/1409.1800} {arXiv:1409.1800 [gr-qc]} \BibitemShut {NoStop}%
\bibitem [{\citenamefont {Hou}\ and\ \citenamefont {Zhu}(2021{\natexlab{a}})}]{Hou:2020wbo}%
  \BibitemOpen
  \bibfield  {author} {\bibinfo {author} {\bibfnamefont {S.}~\bibnamefont {Hou}}\ and\ \bibinfo {author} {\bibfnamefont {Z.-H.}\ \bibnamefont {Zhu}},\ }\bibfield  {title} {\bibinfo {title} {{``Conserved charges'' of the Bondi-Metzner-Sachs algebra in Brans-Dicke theory}},\ }\href {https://doi.org/10.1088/1674-1137/abd087} {\bibfield  {journal} {\bibinfo  {journal} {Chin. Phys. C}\ }\textbf {\bibinfo {volume} {45}},\ \bibinfo {pages} {023122} (\bibinfo {year} {2021}{\natexlab{a}})},\ \Eprint {https://arxiv.org/abs/2008.05154} {arXiv:2008.05154 [gr-qc]} \BibitemShut {NoStop}%
\bibitem [{\citenamefont {Comp{\`e}re}\ and\ \citenamefont {Long}(2016)}]{Compere:2016jwb}%
  \BibitemOpen
  \bibfield  {author} {\bibinfo {author} {\bibfnamefont {G.}~\bibnamefont {Comp{\`e}re}}\ and\ \bibinfo {author} {\bibfnamefont {J.}~\bibnamefont {Long}},\ }\bibfield  {title} {\bibinfo {title} {{Vacua of the gravitational field}},\ }\href {https://doi.org/10.1007/JHEP07(2016)137} {\bibfield  {journal} {\bibinfo  {journal} {JHEP}\ }\textbf {\bibinfo {volume} {07}},\ \bibinfo {pages} {137}},\ \Eprint {https://arxiv.org/abs/1601.04958} {arXiv:1601.04958 [hep-th]} \BibitemShut {NoStop}%
\bibitem [{Note2()}]{Note2}%
  \BibitemOpen
  \bibinfo {note} {In fact, in order to require $\xi ^a$ is a symmetry, $\chi ^{ab}n_b\protect \hat = W'n^a$ for some $W'$ is enough. But this would lead to a much larger symmetry group, which complicates the discussion and is unnecessary.}\BibitemShut {Stop}%
\bibitem [{\citenamefont {Chandrasekaran}\ \emph {et~al.}(2018)\citenamefont {Chandrasekaran}, \citenamefont {Flanagan},\ and\ \citenamefont {Prabhu}}]{Chandrasekaran:2018aop}%
  \BibitemOpen
  \bibfield  {author} {\bibinfo {author} {\bibfnamefont {V.}~\bibnamefont {Chandrasekaran}}, \bibinfo {author} {\bibfnamefont {E.~E.}\ \bibnamefont {Flanagan}},\ and\ \bibinfo {author} {\bibfnamefont {K.}~\bibnamefont {Prabhu}},\ }\bibfield  {title} {\bibinfo {title} {{Symmetries and charges of general relativity at null boundaries}},\ }\href {https://doi.org/10.1007/JHEP11(2018)125} {\bibfield  {journal} {\bibinfo  {journal} {JHEP}\ }\textbf {\bibinfo {volume} {11}},\ \bibinfo {pages} {125}},\ \Eprint {https://arxiv.org/abs/1807.11499} {arXiv:1807.11499 [hep-th]} \BibitemShut {NoStop}%
\bibitem [{\citenamefont {Chandrasekaran}\ \emph {et~al.}(2022)\citenamefont {Chandrasekaran}, \citenamefont {Flanagan}, \citenamefont {Shehzad},\ and\ \citenamefont {Speranza}}]{Chandrasekaran:2021vyu}%
  \BibitemOpen
  \bibfield  {author} {\bibinfo {author} {\bibfnamefont {V.}~\bibnamefont {Chandrasekaran}}, \bibinfo {author} {\bibfnamefont {E.~E.}\ \bibnamefont {Flanagan}}, \bibinfo {author} {\bibfnamefont {I.}~\bibnamefont {Shehzad}},\ and\ \bibinfo {author} {\bibfnamefont {A.~J.}\ \bibnamefont {Speranza}},\ }\bibfield  {title} {\bibinfo {title} {{A general framework for gravitational charges and holographic renormalization}},\ }\href {https://doi.org/10.1142/S0217751X22501056} {\bibfield  {journal} {\bibinfo  {journal} {Int. J. Mod. Phys. A}\ }\textbf {\bibinfo {volume} {37}},\ \bibinfo {pages} {2250105} (\bibinfo {year} {2022})},\ \Eprint {https://arxiv.org/abs/2111.11974} {arXiv:2111.11974 [gr-qc]} \BibitemShut {NoStop}%
\bibitem [{\citenamefont {Chru\'sciel}\ \emph {et~al.}(1993)\citenamefont {Chru\'sciel}, \citenamefont {MacCallum},\ and\ \citenamefont {Singleton}}]{Chrusciel:1993hx}%
  \BibitemOpen
  \bibfield  {author} {\bibinfo {author} {\bibfnamefont {P.~T.}\ \bibnamefont {Chru\'sciel}}, \bibinfo {author} {\bibfnamefont {M.~A.~H.}\ \bibnamefont {MacCallum}},\ and\ \bibinfo {author} {\bibfnamefont {D.~B.}\ \bibnamefont {Singleton}},\ }\bibfield  {title} {\bibinfo {title} {{Gravitational waves in general relativity XIV. Bondi expansions and the polyhomogeneity of $\mathscr I$}},\ }\href {https://doi.org/10.1098/rsta.1995.0004} {\bibfield  {journal} {\bibinfo  {journal} {Phil. Trans. Royal Soc. of London}\ }\textbf {\bibinfo {volume} {A350}},\ \bibinfo {pages} {113} (\bibinfo {year} {1993})},\ \Eprint {https://arxiv.org/abs/gr-qc/9305021} {arXiv:gr-qc/9305021} \BibitemShut {NoStop}%
\bibitem [{\citenamefont {Schwarzschild}(1916)}]{Schwarzschild:1916uq}%
  \BibitemOpen
  \bibfield  {author} {\bibinfo {author} {\bibfnamefont {K.}~\bibnamefont {Schwarzschild}},\ }\bibfield  {title} {\bibinfo {title} {{On the gravitational field of a mass point according to Einstein's theory}},\ }\href@noop {} {\bibfield  {journal} {\bibinfo  {journal} {Sitzungsber. Preuss. Akad. Wiss. Berlin (Math. Phys. )}\ }\textbf {\bibinfo {volume} {1916}},\ \bibinfo {pages} {189} (\bibinfo {year} {1916})},\ \Eprint {https://arxiv.org/abs/physics/9905030} {arXiv:physics/9905030} \BibitemShut {NoStop}%
\bibitem [{\citenamefont {Kerr}(1963)}]{Kerr:1963ud}%
  \BibitemOpen
  \bibfield  {author} {\bibinfo {author} {\bibfnamefont {R.~P.}\ \bibnamefont {Kerr}},\ }\bibfield  {title} {\bibinfo {title} {{Gravitational field of a spinning mass as an example of algebraically special metrics}},\ }\href {https://doi.org/10.1103/PhysRevLett.11.237} {\bibfield  {journal} {\bibinfo  {journal} {Phys. Rev. Lett.}\ }\textbf {\bibinfo {volume} {11}},\ \bibinfo {pages} {237} (\bibinfo {year} {1963})}\BibitemShut {NoStop}%
\bibitem [{\citenamefont {Griffiths}\ \emph {et~al.}(2006)\citenamefont {Griffiths}, \citenamefont {Krtous},\ and\ \citenamefont {Podolsky}}]{Griffiths:2006tk}%
  \BibitemOpen
  \bibfield  {author} {\bibinfo {author} {\bibfnamefont {J.~B.}\ \bibnamefont {Griffiths}}, \bibinfo {author} {\bibfnamefont {P.}~\bibnamefont {Krtous}},\ and\ \bibinfo {author} {\bibfnamefont {J.}~\bibnamefont {Podolsky}},\ }\bibfield  {title} {\bibinfo {title} {{Interpreting the C-metric}},\ }\href {https://doi.org/10.1088/0264-9381/23/23/008} {\bibfield  {journal} {\bibinfo  {journal} {Class. Quant. Grav.}\ }\textbf {\bibinfo {volume} {23}},\ \bibinfo {pages} {6745} (\bibinfo {year} {2006})},\ \Eprint {https://arxiv.org/abs/gr-qc/0609056} {arXiv:gr-qc/0609056} \BibitemShut {NoStop}%
\bibitem [{\citenamefont {Ashtekar}\ and\ \citenamefont {Dray}(1981)}]{Ashtekar:1981ar}%
  \BibitemOpen
  \bibfield  {author} {\bibinfo {author} {\bibfnamefont {A.}~\bibnamefont {Ashtekar}}\ and\ \bibinfo {author} {\bibfnamefont {T.}~\bibnamefont {Dray}},\ }\bibfield  {title} {\bibinfo {title} {{On the Existence of Solutions to Einstein's Equation With Nonzero Bondi News}},\ }\href {https://doi.org/10.1007/BF01209313} {\bibfield  {journal} {\bibinfo  {journal} {Commun. Math. Phys.}\ }\textbf {\bibinfo {volume} {79}},\ \bibinfo {pages} {581} (\bibinfo {year} {1981})}\BibitemShut {NoStop}%
\bibitem [{\citenamefont {Hou}\ \emph {et~al.}(2022{\natexlab{a}})\citenamefont {Hou}, \citenamefont {Zhu},\ and\ \citenamefont {Zhu}}]{Hou:2021bxz}%
  \BibitemOpen
  \bibfield  {author} {\bibinfo {author} {\bibfnamefont {S.}~\bibnamefont {Hou}}, \bibinfo {author} {\bibfnamefont {T.}~\bibnamefont {Zhu}},\ and\ \bibinfo {author} {\bibfnamefont {Z.-H.}\ \bibnamefont {Zhu}},\ }\bibfield  {title} {\bibinfo {title} {{Conserved charges in Chern-Simons modified theory and memory effects}},\ }\href {https://doi.org/10.1088/1475-7516/2022/04/032} {\bibfield  {journal} {\bibinfo  {journal} {JCAP}\ }\textbf {\bibinfo {volume} {04}}\bibfield  {number} {\bibinfo  {number} { (04)},\ \bibinfo {pages} {032}},\ }\Eprint {https://arxiv.org/abs/2112.13049} {arXiv:2112.13049 [gr-qc]} \BibitemShut {NoStop}%
\bibitem [{\citenamefont {Hou}\ and\ \citenamefont {Zhu}(2021{\natexlab{b}})}]{Hou:2020tnd}%
  \BibitemOpen
  \bibfield  {author} {\bibinfo {author} {\bibfnamefont {S.}~\bibnamefont {Hou}}\ and\ \bibinfo {author} {\bibfnamefont {Z.-H.}\ \bibnamefont {Zhu}},\ }\bibfield  {title} {\bibinfo {title} {{Gravitational memory effects and Bondi-Metzner-Sachs symmetries in scalar-tensor theories}},\ }\href {https://doi.org/10.1007/JHEP01(2021)083} {\bibfield  {journal} {\bibinfo  {journal} {JHEP}\ }\textbf {\bibinfo {volume} {01}},\ \bibinfo {pages} {083}},\ \Eprint {https://arxiv.org/abs/2005.01310} {arXiv:2005.01310 [gr-qc]} \BibitemShut {NoStop}%
\bibitem [{\citenamefont {Tahura}\ \emph {et~al.}(2021)\citenamefont {Tahura}, \citenamefont {Nichols}, \citenamefont {Saffer}, \citenamefont {Stein},\ and\ \citenamefont {Yagi}}]{Tahura:2020vsa}%
  \BibitemOpen
  \bibfield  {author} {\bibinfo {author} {\bibfnamefont {S.}~\bibnamefont {Tahura}}, \bibinfo {author} {\bibfnamefont {D.~A.}\ \bibnamefont {Nichols}}, \bibinfo {author} {\bibfnamefont {A.}~\bibnamefont {Saffer}}, \bibinfo {author} {\bibfnamefont {L.~C.}\ \bibnamefont {Stein}},\ and\ \bibinfo {author} {\bibfnamefont {K.}~\bibnamefont {Yagi}},\ }\bibfield  {title} {\bibinfo {title} {{Brans-Dicke theory in Bondi-Sachs form: Asymptotically flat solutions, asymptotic symmetries and gravitational-wave memory effects}},\ }\href {https://doi.org/10.1103/PhysRevD.103.104026} {\bibfield  {journal} {\bibinfo  {journal} {Phys. Rev. D}\ }\textbf {\bibinfo {volume} {103}},\ \bibinfo {pages} {104026} (\bibinfo {year} {2021})},\ \Eprint {https://arxiv.org/abs/2007.13799} {arXiv:2007.13799 [gr-qc]} \BibitemShut {NoStop}%
\bibitem [{\citenamefont {Seraj}(2021)}]{Seraj:2021qja}%
  \BibitemOpen
  \bibfield  {author} {\bibinfo {author} {\bibfnamefont {A.}~\bibnamefont {Seraj}},\ }\bibfield  {title} {\bibinfo {title} {{Gravitational breathing memory and dual symmetries}},\ }\href {https://doi.org/10.1007/JHEP05(2021)283} {\bibfield  {journal} {\bibinfo  {journal} {JHEP}\ }\textbf {\bibinfo {volume} {05}},\ \bibinfo {pages} {283}},\ \Eprint {https://arxiv.org/abs/2103.12185} {arXiv:2103.12185 [hep-th]} \BibitemShut {NoStop}%
\bibitem [{\citenamefont {Hou}\ \emph {et~al.}(2022{\natexlab{b}})\citenamefont {Hou}, \citenamefont {Zhu},\ and\ \citenamefont {Zhu}}]{Hou:2021oxe}%
  \BibitemOpen
  \bibfield  {author} {\bibinfo {author} {\bibfnamefont {S.}~\bibnamefont {Hou}}, \bibinfo {author} {\bibfnamefont {T.}~\bibnamefont {Zhu}},\ and\ \bibinfo {author} {\bibfnamefont {Z.-H.}\ \bibnamefont {Zhu}},\ }\bibfield  {title} {\bibinfo {title} {{Asymptotic analysis of Chern-Simons modified gravity and its memory effects}},\ }\href {https://doi.org/10.1103/PhysRevD.105.024025} {\bibfield  {journal} {\bibinfo  {journal} {Phys. Rev. D}\ }\textbf {\bibinfo {volume} {105}},\ \bibinfo {pages} {024025} (\bibinfo {year} {2022}{\natexlab{b}})},\ \Eprint {https://arxiv.org/abs/2109.04238} {arXiv:2109.04238 [gr-qc]} \BibitemShut {NoStop}%
\bibitem [{\citenamefont {Ilkhchi}\ \emph {et~al.}(2026)\citenamefont {Ilkhchi}, \citenamefont {Akbarieh},\ and\ \citenamefont {Hou}}]{Ilkhchi:2025byh}%
  \BibitemOpen
  \bibfield  {author} {\bibinfo {author} {\bibfnamefont {P.~S.}\ \bibnamefont {Ilkhchi}}, \bibinfo {author} {\bibfnamefont {A.~R.}\ \bibnamefont {Akbarieh}},\ and\ \bibinfo {author} {\bibfnamefont {S.}~\bibnamefont {Hou}},\ }\bibfield  {title} {\bibinfo {title} {{Gravitational memory effect in a massless vector field model}},\ }\href {https://doi.org/10.1103/kynk-69nr} {\bibfield  {journal} {\bibinfo  {journal} {Phys. Rev. D}\ }\textbf {\bibinfo {volume} {114}},\ \bibinfo {pages} {024030} (\bibinfo {year} {2026})},\ \Eprint {https://arxiv.org/abs/2512.01578} {arXiv:2512.01578 [gr-qc]} \BibitemShut {NoStop}%
\bibitem [{\citenamefont {Hindmarsh}\ and\ \citenamefont {Kibble}(1995)}]{Hindmarsh:1994re}%
  \BibitemOpen
  \bibfield  {author} {\bibinfo {author} {\bibfnamefont {M.~B.}\ \bibnamefont {Hindmarsh}}\ and\ \bibinfo {author} {\bibfnamefont {T.~W.~B.}\ \bibnamefont {Kibble}},\ }\bibfield  {title} {\bibinfo {title} {{Cosmic strings}},\ }\href {https://doi.org/10.1088/0034-4885/58/5/001} {\bibfield  {journal} {\bibinfo  {journal} {Rept. Prog. Phys.}\ }\textbf {\bibinfo {volume} {58}},\ \bibinfo {pages} {477} (\bibinfo {year} {1995})},\ \Eprint {https://arxiv.org/abs/hep-ph/9411342} {arXiv:hep-ph/9411342} \BibitemShut {NoStop}%
\bibitem [{\citenamefont {Plebanski}\ and\ \citenamefont {Demianski}(1976)}]{Plebanski:1976gy}%
  \BibitemOpen
  \bibfield  {author} {\bibinfo {author} {\bibfnamefont {J.~F.}\ \bibnamefont {Plebanski}}\ and\ \bibinfo {author} {\bibfnamefont {M.}~\bibnamefont {Demianski}},\ }\bibfield  {title} {\bibinfo {title} {{Rotating, charged, and uniformly accelerating mass in general relativity}},\ }\href {https://doi.org/10.1016/0003-4916(76)90240-2} {\bibfield  {journal} {\bibinfo  {journal} {Annals Phys.}\ }\textbf {\bibinfo {volume} {98}},\ \bibinfo {pages} {98} (\bibinfo {year} {1976})}\BibitemShut {NoStop}%
\bibitem [{\citenamefont {Newman}\ and\ \citenamefont {Penrose}(1962)}]{Newman:1961qr}%
  \BibitemOpen
  \bibfield  {author} {\bibinfo {author} {\bibfnamefont {E.}~\bibnamefont {Newman}}\ and\ \bibinfo {author} {\bibfnamefont {R.}~\bibnamefont {Penrose}},\ }\bibfield  {title} {\bibinfo {title} {An approach to gravitational radiation by a method of spin coefficients},\ }\href {https://doi.org/10.1063/1.1724257} {\bibfield  {journal} {\bibinfo  {journal} {J. Math. Phys.}\ }\textbf {\bibinfo {volume} {3}},\ \bibinfo {pages} {566} (\bibinfo {year} {1962})},\ \bibinfo {note} {[Errata: J.Math.Phys.4,no.7,998(1963)]}\BibitemShut {NoStop}%
\end{thebibliography}%

\end{document}